\documentclass[11pt,a4paper]{article}
\usepackage[top=25mm,bottom=25mm,left=25mm,right=25mm]{geometry}
\usepackage{iftex}
\ifPDFTeX\usepackage[T1]{fontenc}\usepackage{lmodern}\fi
\usepackage{amsmath,amssymb}
\usepackage{bm}
\usepackage{booktabs}
\usepackage{graphicx}
\usepackage{tikz}
\ifPDFTeX\usepackage[scaled=0.92]{helvet}\else\usepackage[no-math]{fontspec}\fi
\usetikzlibrary{arrows.meta}
\usepackage[font=small,labelfont=bf,labelsep=space]{caption}
\usepackage[super,sort&compress,comma]{natbib}
\usepackage{titlesec}
\usepackage{setspace}
\usepackage[colorlinks=true,linkcolor=blue,citecolor=blue,urlcolor=blue]{hyperref}

\titleformat{\section}{\normalfont\large\bfseries}{}{0pt}{}
\titleformat{\subsection}{\normalfont\normalsize\bfseries}{}{0pt}{}
\titlespacing*{\section}{0pt}{1.4em}{0.4em}
\titlespacing*{\subsection}{0pt}{1.0em}{0.2em}
\renewcommand{\figurename}{Fig.}

\newcommand{\TV}{\mathrm{TV}}
\newcommand{\Tc}{\mathcal{T}}
\newcommand{\E}{\mathbb{E}}
\newcommand{\Bexc}{\mathcal{T}_{\mathrm{exc}}}
\newcommand{\dF}{\delta F}
\newcommand{\sshift}{\sigma_{\mathrm{shift}}}

\newcommand{\avg}[1]{\langle #1\rangle_k}
\newcommand{\SI}[1]{Supplementary Section~#1}
\newcommand{\Tr}{\operatorname{Tr}}
\newcommand{\pf}{\textit{Proof.}}
\newcommand{\qed}{\hfill$\square$}

\title{\Large\bfseries Optimal-transport bounds on the quantum geometric response}

\author{Daemo Kang$^{1,2,*}$ and Naoto Nagaosa$^{2,3}$}
\date{}

\begin{document}
\maketitle
\vspace{-3.2em}
\begin{center}\small
$^{1}$Department of Applied Physics, The University of Tokyo, Tokyo 113-8656, Japan\\
$^{2}$RIKEN Center for Emergent Matter Science (CEMS), Wako 351-0198, Japan\\
$^{3}$Fundamental Quantum Science Program (FQSP), TRIP Headquarters, RIKEN, Wako 351-0198, Japan\\
$^{*}$e-mail: daemo-kang@g.ecc.u-tokyo.ac.jp
\end{center}
\vspace{-0.5em}

\begin{abstract}
\noindent\textbf{The quantum geometry of Bloch bands connects material responses to quantum information through the quantum Fisher information, which quantifies local distinguishability. Here we use optimal transport to characterize these responses through the spatial distance over which probability is moved. In a one-dimensional two-band insulator, the polarization and the frequency-integrated linear and shift-current responses are related to the first three cumulants of the Wannier density. Transport costs constrain these responses. At first order, the charge times distance moved in a pumping cycle is bounded below by the Chern number, with equality when the density slides without deforming. At second order, the cost of transporting the Wannier state onto itself is set by the quantum metric and gives the integrated absorption. At third order, the integrated shift current is bounded above by the cost of moving the Wannier density onto its mirror image. Multiband and higher-dimensional shift currents obey a related bound from transporting the optical excitation density. Optimal transport thus provides an information-geometric framework for nonlinear responses that goes beyond the Fisher metric and offers a new perspective on quantum materials.}
\end{abstract}

Quantum geometry, the geometry of Bloch wavefunctions in momentum space, has become a common language for the responses of quantum materials \cite{xiao_berry_2010,torma_essay_2023,yu_quantum_2025,gao_quantum_2026}. The Berry phase underlies the polarization and quantized charge pumping \cite{thouless_quantization_1983}, the quantum metric the optical absorption and the spread of Wannier functions \cite{souza_polarization_2000,marzari_maximally_2012}, and the shift vector the shift current, the d.c.\ current that light generates in a crystal without inversion symmetry \cite{sipe_second-order_2000,young_first_2012,morimoto_topological_2016,fregoso_quantitative_2017,ahn_low-frequency_2020,ahn_riemannian_2022,morimoto_geometric_2023}. Through sum rules and positivity, geometry also bounds the energy gap, the dielectric response and the orbital magnetization \cite{onishi_fundamental_2024,onishi_quantum_2025,shinada_quantum_2025}.

Geometry is also what connects quantum materials to quantum information. The quantum metric is one quarter of the quantum Fisher information \cite{provost_riemannian_1980,braunstein_statistical_1994}, which measures how well neighbouring quantum states can be distinguished, signals quantum phase transitions \cite{zanardi_information-theoretic_2007} and can be read from response functions \cite{hauke_measuring_2016,kolodrubetz_geometry_2017}. Information geometry \cite{amari_information_2016} offers complementary ways to compare probability distributions. Divergences, whose infinitesimal form is the Fisher metric, compare their weights pointwise, whereas optimal transport (OT) explicitly incorporates the spatial distance over which probability is redistributed \cite{villani_optimal_2009,santambrogio_optimal_2015,amari_information_2018}. For geometric responses of materials, this distinction motivates studying the transport of Wannier densities. Stochastic thermodynamics uses Wasserstein distances to bound finite-time dissipation and derive speed limits and trade-off relations \cite{aurell_optimal_2011,van_vu_thermodynamic_2023,ito_geometric_2024}.

\begin{figure}[tp]
\centering
\includegraphics[width=0.87\textwidth]{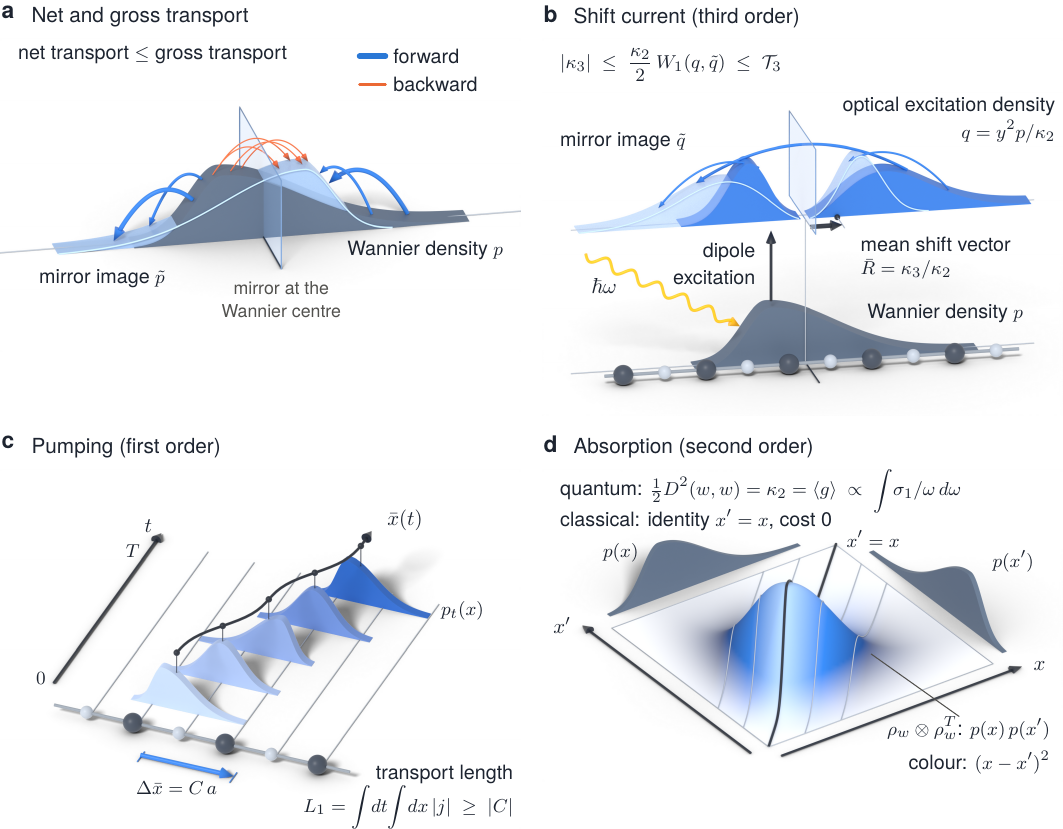}\\[0.6em]
\resizebox{\textwidth}{!}{%
\begin{tikzpicture}[line cap=round,
  cell/.style={anchor=west,align=left,inner sep=0pt,font=\small\sffamily}]
  \node[anchor=west,inner sep=0pt,font=\normalsize\sffamily\bfseries] at (0,0.8) {e};
  \draw[line width=0.8pt] (0,0.38)--(18.85,0.38);
  \draw[line width=0.5pt] (0,-0.32)--(18.85,-0.32);
  \draw[line width=0.8pt] (0,-4.12)--(18.85,-4.12);
  \node[cell] at (0,0) {Order};
  \node[cell] at (1.6,0) {Cumulant of $p(x)$};
  \node[cell] at (4.3,0) {Quantum geometry};
  \node[cell] at (7.9,0) {Response};
  \node[cell] at (11.9,0) {Transport};
  \node[cell] at (0.3,-0.95) {1};
  \node[cell] at (1.6,-0.95) {centre $\kappa_1$};
  \node[cell] at (4.3,-0.95) {Zak phase $\gamma_{\mathrm{Zak}}/2\pi$};
  \node[cell] at (7.9,-0.95) {\shortstack[l]{polarization,\\ pumped charge}};
  \node[cell] at (11.9,-0.95) {\shortstack[l]{$L_1\ge|C|$: response bounds transport\\ from below; equality when $p(x)$ slides rigidly}};
  \node[cell] at (0.3,-2.05) {2};
  \node[cell] at (1.6,-2.05) {spread $\kappa_2$};
  \node[cell] at (4.3,-2.05) {\shortstack[l]{average quantum\\ metric $\avg{g}$}};
  \node[cell] at (7.9,-2.05) {\shortstack[l]{integrated absorption\\ $\int\!\sigma_1/\omega\,d\omega$}};
  \node[cell] at (11.9,-2.05) {\shortstack[l]{$\tfrac12D^2(w,w)=\kappa_2$: transport cost\\ equals response}};
  \node[cell] at (0.3,-3.3) {3};
  \node[cell] at (1.6,-3.3) {\shortstack[l]{third cumulant\\ $\kappa_3$}};
  \node[cell] at (4.3,-3.3) {\shortstack[l]{weighted shift vector\\ $\avg{|r_{cv}|^2R_{cv}}$}};
  \node[cell] at (7.9,-3.3) {\shortstack[l]{integrated shift current\\ $\int\!\sshift\,d\omega$}};
  \node[cell] at (11.9,-3.3) {\shortstack[l]{$|\kappa_3|\le \Tc_3$: transport bounds response\\ from above; near saturation at generic gap\\ closings in the smoothed models studied}};
\end{tikzpicture}}
\caption{\textbf{Optimal transport of the Wannier density at three orders of response.} \textbf{a}, Net and gross transport. The Wannier density $p(y)$ (dark) and its mirror image $\tilde p(y)=p(-y)$ (light), reflected in a mirror at the Wannier centre $y=0$, lie on the same line. To turn $p(y)$ into $\tilde p(y)$, the common part stays and the rest is moved by an optimal plan, either along the net displacement (forward, blue) or against it (backward, orange). The net transport is the difference of the two parts and the gross transport is their sum, so net never exceeds gross. The same comparison underlies \textbf{b} and \textbf{c}. \textbf{b}, Shift current (third order). When moving mass from $y$ to $z$ costs $|y^3-z^3|$, the net transport in \textbf{a} is $2|\kappa_3|$ and the gross transport is $2\Tc_3=\Tc_{|y^3-z^3|}(p,\tilde p)$, which gives $|\kappa_3|\le\Tc_3$. Dipole excitation turns the Wannier density $p(y)$ (below) into the optical excitation density $q(y)=y^2p(y)/\kappa_2$ (above, dark blue), which vanishes at the Wannier centre. The centre of $q(y)$ is displaced from the Wannier centre by the dipole-weighted mean shift vector $\bar R=\kappa_3/\kappa_2$. Carrying $q(y)$ onto its mirror image $\tilde q(y)$ (light) gives the sharper bound $|\kappa_3|\le(\kappa_2/2)\,W_1(q,\tilde q)\le\Tc_3$. For the density drawn here all of the transport of $q(y)$ is forward, so the first inequality is an equality. \textbf{c}, Pumping (first order). Over a pumping cycle of period $T$ the density $p_t(x)$ changes shape and moves by $C$ lattice constants $a$; the transport length $L_1$ is at least $|C|$. \textbf{d}, Absorption (second order). Classically a density is carried onto itself at no cost by the identity, $x'=x$ (diagonal). In quantum OT the only plan that carries the pure state $\rho_w=|w\rangle\langle w|$ onto itself is the product $\rho_w\otimes\rho_w^{T}$ (surface). The colour shows the cost $(x-x')^2$, and its mean $D^2(w,w)=2\kappa_2$ gives the integrated absorption. \textbf{e}, The first three cumulants $\kappa_n$ of $p(x)$, the quantum-geometric quantities and responses they give, and the transport relation at each order. The identification of the integrated shift current with the third cumulant assumes one occupied and one empty band.}
\label{fig:overview}
\end{figure}

Here we bring OT to the quantum geometry of materials. We first consider a one-dimensional insulator with one occupied and one empty band. The occupied band fixes its maximally localized Wannier function (MLWF) $w$ up to a global phase and a lattice translation. The centre, variance and third cumulant of its density $p(x)=|w(x)|^2$ determine the polarization, integrated optical absorption and integrated shift current, respectively \cite{souza_polarization_2000,marzari_maximally_2012,patankar_resonance-enhanced_2018,avdoshkin_multistate_2025} (Fig.~\ref{fig:overview}). The transport of $p(x)$ controls all three, with a different relation at each order (Fig.~\ref{fig:overview}e). At first order the transport length of a pumping cycle is at least the Chern number, so the response bounds the transport from below. At second order the cost of transporting the Wannier state onto itself is set by the quantum metric, so transport and response coincide. At third order, our main result, the transport bounds the response from above. The shift current is a nonlinear response that the bounds of refs.~\citenum{onishi_fundamental_2024,onishi_quantum_2025,shinada_quantum_2025} do not address. Tan and Rappe bounded it for tight-binding crystals through the hopping strength, the band gap and the lattice geometry \cite{tan_upper_2019}. Here we derive a bound from the Wannier density of the ground state alone, which needs no model of the hopping and which the response can nearly saturate:
\begin{equation}
\Big|\int_0^\infty\!\sshift(\omega)\,d\omega\Big|\;\le\;\frac{\pi e^3}{2\hbar^2}\,\Tc_{|y^3-z^3|}(p,\tilde p),
\label{eq:main}
\end{equation}
where $\sshift$ is the shift-current conductivity, $\tilde p(y)=p(-y)$ is the mirror image of the Wannier density $p(y)$, with $y$ measured from its centre, and $\Tc_{|y^3-z^3|}$ is the minimal cost of transporting $p(y)$ onto $\tilde p(y)$ when moving mass from $y$ to $z$ costs $|y^3-z^3|$. A lopsided density has to be rearranged to become its mirror image (Fig.~\ref{fig:overview}a). The cost of this rearrangement quantifies the reflection asymmetry of the Wannier density about its centre. The shift current counts the net transport in this rearrangement, the bound counts the gross transport, and net never exceeds gross. The same statement gives the first-order bound.

Near gap closings, the integrated response can itself diverge \cite{patankar_resonance-enhanced_2018}. The difference between the bound and the response is twice the backward transport contribution. If this contribution remains bounded while the response diverges, the bound becomes asymptotically tight in relative terms. Numerical results support this mechanism near generic gap closings after smoothing the density over one lattice constant. A sharper bound expresses the response as at most the linear optical weight times a transport distance, and extends to multiple bands through the optical excitation density. Together with the Fisher metric, OT places responses of different orders in one information-geometric framework, which we expect to guide the search for materials with large nonlinear responses. Lengths are in units of the lattice constant $a$. Equations for conductivities keep $\hbar$ and $e$, and elsewhere $\hbar=e=1$.

\section*{Responses as cumulants of the Wannier density}

Consider an isolated band in one dimension with cell-periodic Bloch functions $u_k$. In the MLWF gauge the Berry connection $A(k)=i\langle u_k|\partial_ku_k\rangle$ is constant, and the cumulants $\kappa_n$ of $p(x)$ are \cite{souza_polarization_2000,marzari_maximally_2012,patankar_resonance-enhanced_2018,avdoshkin_multistate_2025}
\begin{equation}
\kappa_1=\frac{\gamma_{\mathrm{Zak}}}{2\pi},\qquad
\kappa_2=\avg{g},\qquad
\kappa_3=-\avg{\mathrm{Im}\langle\eta|\partial_k\eta\rangle+A\,g}.
\label{eq:cumulants}
\end{equation}
Here $\gamma_{\mathrm{Zak}}$ is the Zak phase, $\avg{\cdot}$ is the Brillouin-zone average, $g=\langle\partial_ku|Q|\partial_ku\rangle$ is the quantum metric with $Q=1-|u\rangle\langle u|$, and $|\eta\rangle=Q|\partial_ku\rangle$. The expression for $\kappa_3$ is gauge invariant. For a two-band Hamiltonian $H=\bm d(k)\cdot\bm\sigma$, with $\bm\sigma$ the Pauli matrices and $\hat{\bm d}=\bm d/|\bm d|$, it reduces to $\kappa_3=\avg{|r_{cv}|^2R_{cv}}=\tfrac14\avg{\hat{\bm d}\cdot(\partial_k\hat{\bm d}\times\partial_k^2\hat{\bm d})}$, where $r_{cv}$ is the interband Berry connection and $R_{cv}$ the shift vector. The MLWF cumulants coincide with the gauge-invariant cumulants of the polarization distribution \cite{souza_polarization_2000} for $n\le3$.

With $\sigma_1(\omega)$ the real part of the optical conductivity at frequency $\omega$, the optical sum rules for one occupied and one empty band \cite{souza_polarization_2000,patankar_resonance-enhanced_2018,avdoshkin_multistate_2025} read
\begin{equation}
\int_0^\infty\!\frac{\sigma_1}{\omega}\,d\omega=\frac{\pi e^2}{\hbar}\,\kappa_2,\qquad
\int_0^\infty\!\sshift\,d\omega=-\frac{\pi e^3}{\hbar^2}\,\kappa_3.
\label{eq:sumrules}
\end{equation}
The MLWF is an eigenstate of the projected position operator, $PXP|w\rangle=\kappa_1|w\rangle$, where $P$ projects onto the occupied band. All smooth Wannier gauges give the same centre modulo $a$. For nonconstant $A(k)$ the density's variance exceeds $\avg g$ and its third cumulant can lie on either side of $\kappa_3$ (Methods and \SI{1}).

\section*{Optimal transport on a line}

A transport plan (coupling) between distributions $\mu$ and $\nu$ on the line is a joint probability measure $\pi$ with these marginals. It specifies how much mass moves from $x$ to $y$. For a cost function $c(x,y)$, the OT cost is
\begin{equation}
\Tc_c(\mu,\nu)=\min_{\pi}\iint c(x,y)\,\pi(x,y)\,dx\,dy,
\label{eq:ot}
\end{equation}
and the Wasserstein distance $W_1$ is the cost for $c=|x-y|$ \cite{villani_optimal_2009,santambrogio_optimal_2015}. We use three forms of one observation, that net transport never exceeds gross transport (Methods).

First, means. Every plan shifts the mean by the same amount, $\iint(y-x)\,\pi(x,y)\,dx\,dy=\int y\,\nu(y)\,dy-\int x\,\mu(x)\,dx$, and this net displacement cannot exceed the gross displacement $\iint|y-x|\,\pi(x,y)\,dx\,dy$. A difference of means therefore never exceeds $W_1$. The same holds when a move from $x$ to $y$ is counted as $\varphi(y)-\varphi(x)$ for a function $\varphi$:
\[
\Big|\int\varphi(x)\,[\nu(x)-\mu(x)]\,dx\Big|\;\le\;\Tc_{|\varphi(x)-\varphi(y)|}(\mu,\nu).
\]
The third-order bounds use this form, with $\varphi$ the cube of the position measured from the Wannier centre.

Second, cuts. Let $F_\mu(x)=\int_{-\infty}^{x}\mu(x')\,dx'$ be the cumulative distribution of $\mu$, the mass to the left of a cut at $x$. Transport changes this mass to $F_\nu(x)$, so the net mass that crosses the cut to the right is $F_\mu(x)-F_\nu(x)$ for every plan. The plan that keeps the mass in order crosses each cut in one direction only and is optimal. Hence, for an increasing function $\varphi$,
\begin{equation}
\Tc_{|\varphi(x)-\varphi(y)|}(\mu,\nu)=\int|F_\mu(x)-F_\nu(x)|\,\varphi'(x)\,dx,
\label{eq:1d}
\end{equation}
and $\varphi(x)=x$ gives $W_1$.

Third, flows. If $\partial_tp_t(x)+\partial_xj(x,t)=0$, the current $j(x,t)$ is the rate at which mass crosses a cut, so the density moves at the speed $\int|j(x,t)|\,dx$ in $W_1$, while its centre moves at $\int j(x,t)\,dx$.

At first order we compare Wannier densities at successive parameter values (Fig.~\ref{fig:overview}c), and at third order the density with its mirror image (Fig.~\ref{fig:overview}a). In both cases the response is given by a net displacement and so never exceeds the transport cost. At second order we compare the Wannier state with itself. The integrated absorption measures the variance, half the mean squared distance between two independent draws from $p(x)$. Classical OT transports only the density and pairs each position with itself, so its self-cost vanishes whatever the spread. Quantum OT \cite{de_palma_quantum_2021} transports the pure Wannier state, which allows only independent pairing, so its self-cost is twice the variance (Fig.~\ref{fig:overview}d and Methods).

\section*{First order: the Chern number bounds the transport}

We start with the first cumulant, which involves only the occupied band. Let the Hamiltonian depend periodically on a parameter $t\in[0,T]$, which is time in a charge pump or the transverse momentum $k_y$ in a two-dimensional Chern insulator. Let $p_t(x)$ be the MLWF density at $t$ and $\bar x(t)$ its centre. Over one cycle the centre moves by $\bar x(T)-\bar x(0)=C$ lattice constants, where $C$ is the Chern number of the occupied band on the torus of $k$ and $t$ \cite{thouless_quantization_1983,soluyanov_computing_2011,yu_universal_2025}.

The path length of the centre, $\TV=\int_0^T|d\bar x/dt|\,dt$, is its total variation. It counts motion in both directions and is therefore at least $|C|$. The transport length $L_1$ is the path length of the whole density, measured in $W_1$. Let $j(x,t)=-\partial_tF_t(x)$ be the flow that carries the density, with $F_t(x)$ the cumulative distribution of $p_t(x)$. By the third form above, the density moves at the speed $\int|j(x,t)|\,dx$ and its centre at $d\bar x/dt=\int j(x,t)\,dx$. Gross against net at each $t$ gives
\begin{equation}
L_1=\int_0^T\!\!dt\!\int\!dx\,|j(x,t)|\;\ge\;\TV=\int_0^T\!\!dt\,\Big|\!\int\!dx\,j(x,t)\Big|\;\ge\;|C|.
\label{eq:L1}
\end{equation}
A cycle that pumps $C$ electrons must move at least $|C|$ units of charge times distance. The slack is twice the backflow,
\begin{equation}
L_1-\TV=2\int_0^T\!\!dt\,\min\Big(\!\int\!j_+(x,t)\,dx,\int\!j_-(x,t)\,dx\Big),\qquad j_\pm(x,t)=\max(\pm j(x,t),0).
\label{eq:backflow}
\end{equation}
Equality $L_1=|C|$ therefore requires a cycle without backflow whose centre never turns back. A density that slides without deforming realizes it. In a pump driven by a periodic potential that moves at constant speed, the MLWF moves with the potential and $L_1=\TV=|C|=1$. A Landau level is the same case with $t=k_y$, because in the Landau gauge the centre of the oscillator, and with it the hybrid Wannier function, moves linearly with $k_y$ (\SI{2}). In general the density also deforms as it moves (Fig.~\ref{fig:overview}c).

In an adiabatic pump, summing $j$ over all translated Wannier functions gives the current of the filled band (\SI{2}).

The actual dynamics adds a time scale. In a nearest-neighbour chain with one particle per unit cell, the hopping amplitudes and bond lengths set a maximal speed $v_{\max}$, and pumping $C$ particles takes a time $T\ge|C|/v_{\max}$ (Methods), an instance of the OT speed limits of refs.~\citenum{van_vu_thermodynamic_2023,van_vu_topological_2023,hamazaki_speed_2022}.

\section*{Second order: transport cost equals response}

A quantum coupling of $\rho$ and $\sigma$ is a joint state with marginals $\sigma$ and $\rho^T$, using the position-basis transpose \cite{de_palma_quantum_2021}. Minimizing the mean squared position separation over these couplings defines $D^2(\rho,\sigma)$. For the pure Wannier state $\rho_w=|w\rangle\langle w|$, the only coupling with itself is $\rho_w\otimes\rho_w^T$, with joint position density $p(x)p(x')$ (Fig.~\ref{fig:overview}d). With the optical sum rule~\eqref{eq:sumrules} we obtain
\begin{equation}
\tfrac12\,D^2(w,w)=\kappa_2=\avg{g},\qquad
\int_0^\infty\!\frac{\sigma_1}{\omega}\,d\omega=\frac{\pi e^2}{2\hbar}\,D^2(w,w).
\label{eq:selfcost}
\end{equation}
Independence in the unique coupling gives the first equality. The constant Berry connection of the MLWF gives the second. A mixture of position eigenstates with the same density has zero self-cost, so the self-cost measures the quantum part of the position spread (Methods; see also ref.~\citenum{camacho_critical_2025}). Since $g$ is one quarter of the quantum Fisher information, the divergence-based and transport-based sides of information geometry meet here.

\section*{Third order: transport bounds the shift current}

Let $Y=X-\bar x$ be the position measured from the Wannier centre, with distribution $p(y)$. Then $-Y$ has the mirror distribution $\tilde p(y)=p(-y)$. Take any plan $\pi(y,z)$ that turns $p(y)$ into $\tilde p(y)$, and measure the displacement of the mass moved from $y$ to $z$ in the cubed coordinate, as $y^3-z^3$. Every plan gives the same mean $\E[Y^3]-\E[(-Y)^3]=2\kappa_3$, with $\E$ denoting expectation. The net displacement therefore obeys
\begin{equation}
2|\kappa_3|=\Big|\iint(y^3-z^3)\,\pi\,dy\,dz\Big|\;\le\;\min_\pi\iint|y^3-z^3|\,\pi\,dy\,dz=\Tc_{|y^3-z^3|}(p,\tilde p).
\label{eq:oneline}
\end{equation}
With the sum rule \eqref{eq:sumrules} this is Eq.~\eqref{eq:main}. We write $\Tc_3:=\tfrac12\,\Tc_{|y^3-z^3|}(p,\tilde p)$ for this third-order transport cost; it is also the cost of carrying $p(y)$ to the nearest distribution symmetric about the Wannier centre (Methods). Comparing a distribution with its mirror image follows Wasserstein measures of asymmetry \cite{kashlak_measuring_2018} and quantile skewness functionals \cite{groeneveld_measuring_1984,macgillivray_skewness_1986} in statistics.

Counting cuts makes both sides explicit. Let $F$ and $\tilde F$ be the cumulative distributions of $p(y)$ and $\tilde p(y)$, and $\dF=\tilde F-F$ their difference. It is even in $y$, and for $y>0$ it is the excess of right over left probability beyond distance $y$, $\dF(y)=\mathrm{Pr}(Y>y)-\mathrm{Pr}(Y<-y)$. Every plan therefore carries the net mass $\dF(y)$ to the left across each of the cuts at $\pm y$, and an optimal plan carries nothing the other way. With the width $d(y^3)=3y^2dy$ of a cut in the cubed coordinate,
\begin{equation}
\kappa_3=\int_0^\infty\!3y^2\,\dF(y)\,dy,\qquad
\Tc_3=\int_0^\infty\!3y^2\,|\dF(y)|\,dy.
\label{eq:B3}
\end{equation}
The part common to $p(y)$ and $\tilde p(y)$ stays where it is (Fig.~\ref{fig:overview}a), and the rest crosses the cuts in the direction set by the sign of $\dF$. Let $I_+$ and $I_-$ be the weights $\int3y^2|\dF|\,dy$ of the parts of $\dF$ with the sign of $\kappa_3$ (forward) and with the opposite sign (backward). Then $|\kappa_3|=I_+-I_-$ and $\Tc_3=I_++I_-$ are half the net and half the gross transport cost in Eq.~\eqref{eq:oneline}, and
\begin{equation}
\mathcal R:=\frac{|\kappa_3|}{\Tc_3}=\frac{I_+-I_-}{I_++I_-},\qquad1-\mathcal R=\frac{2I_-}{\Tc_3}.
\label{eq:R}
\end{equation}
We call $\mathcal R$ the saturation ratio of the bound, $\Tc_3-|\kappa_3|=2I_-$ its slack and $1-\mathcal R$ its relative slack.

Two remarks follow. First, equality is impossible for $\kappa_3\neq0$ (Methods). Measured in $y$ instead of $y^3$, the net displacement is $2\E[Y]=0$, so $\int_0^\infty \dF\,dy=0$, $\dF$ changes sign and $I_->0$. Yet $I_-$ is small when the backward part lies near the centre, where the weight $3y^2$ suppresses it. Second, on a lattice $p(y)$ sits on orbital positions whose mirror points are generally not lattice sites. The Kullback--Leibler divergence between $p(y)$ and $\tilde p(y)$ is then infinite while $\Tc_3$ stays finite, but $\dF$ can change sign within every unit cell, adding backward transport. We therefore distinguish the lattice density $p_{\mathrm{lat}}(y)$, the Wannier density itself, from the smoothed density $p_{\mathrm{cg}}(y)$ (cg for coarse-grained), its convolution with a uniform distribution over one lattice constant. Smoothing preserves $\kappa_3$, so $\Tc_3[p_{\mathrm{cg}}]$ bounds the same response. We write $\mathcal R_{\mathrm{lat}}$ and $\mathcal R_{\mathrm{cg}}$ for their saturation ratios.

\section*{Optical weight times distance}

A sharper bound follows from the dipole-excited Wannier state $QX|w\rangle$, where $Q$ projects onto the empty band. This state is the superposition of the empty-band Bloch states with the interband matrix elements $r_{cv}(k)$ as amplitudes, so every transition enters with its dipole weight $|r_{cv}|^2$, as in $\kappa_2=\avg{|r_{cv}|^2}$ and $\kappa_3=\avg{|r_{cv}|^2R_{cv}}$. The projected-position eigenvalue equation gives $QX|w\rangle=(X-\bar x)|w\rangle$ (Methods). The position density of this state is therefore $y^2p(y)$, with total weight $\kappa_2$, and its normalized form is the optical excitation density $q(y)=y^2p(y)/\kappa_2$. The mean of $q(y)$, $\bar R:=\kappa_3/\kappa_2=\avg{|r_{cv}|^2R_{cv}}/\avg{|r_{cv}|^2}$, is the shift vector $R_{cv}$ averaged with the dipole weight $|r_{cv}|^2$ (Fig.~\ref{fig:overview}b). With $\tilde q(y)=q(-y)$ the mirror image about the Wannier centre, the inequality for means gives
\begin{equation}
|\kappa_3|\;\le\;\Bexc:=\frac{\kappa_2}{2}\,W_1(q,\tilde q)\;\le\;\Tc_3.
\label{eq:Bexc}
\end{equation}
The first inequality is an equality when all of $q(y)$ moves in one direction. The second states that this excitation-density bound is at least as tight as the cubic bound of Eq.~\eqref{eq:oneline} (Methods). We write $\mathcal R_{\mathrm{exc}}=|\kappa_3|/\Bexc$ for its saturation ratio, evaluated with the lattice density. With both sum rules \eqref{eq:sumrules},
\begin{equation}
\Big|\int_0^\infty\!\sshift\,d\omega\Big|\;\le\;\frac{e}{2\hbar}\,W_1(q,\tilde q)\int_0^\infty\!\frac{\sigma_1}{\omega}\,d\omega.
\label{eq:optical}
\end{equation}
The integrated shift current is at most the linear optical weight times the distance over which the optical excitation density must be moved onto its mirror image.

\section*{Tightness near gap closings}

\begin{figure}[tp]
\centering
\includegraphics[width=\textwidth]{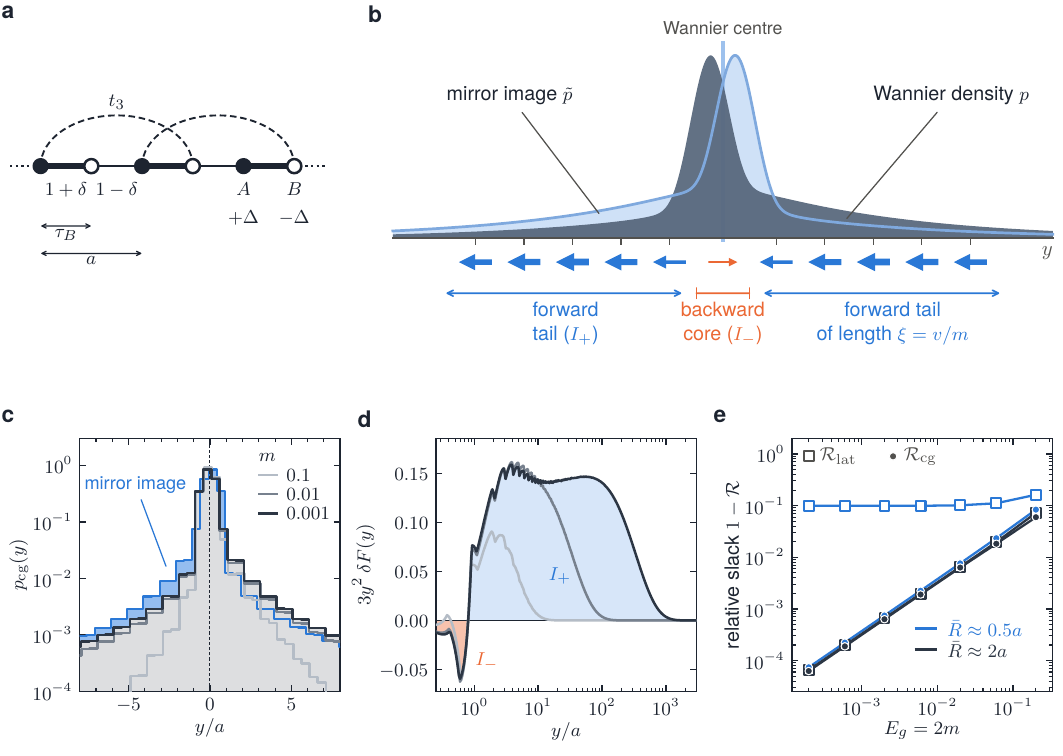}
\caption{\textbf{Tightness of the bounds near a gap closing.} \textbf{a}, The model, a Rice--Mele chain with orbitals $A$ and $B$ at positions $0$ and $\tau_B$ in each unit cell, nearest-neighbour hoppings $1\pm\delta$, third-neighbour hopping $t_3$ (dashed) and staggered potential $\pm\Delta$. \textbf{b}, Schematic of the mechanism. Near a gap closing the Wannier density $p(y)$ (dark) has a compact core and tails of length $\xi=v/m$, and is carried onto its mirror image $\tilde p(y)$ (light). The tails are carried forward and give $I_+$, whereas the core is carried backward and gives $I_-$. \textbf{c}, Smoothed Wannier density $p_{\mathrm{cg}}(y)$ of the parameter set with mean shift vector $\bar R\approx2a$ at three values of the half gap $m$, with $y$ the position measured from the Wannier centre, and the mirror image of the density at the smallest of the three (blue). Closing the gap lengthens the tails and leaves the core nearly unchanged. \textbf{d}, Integrand $3y^2\dF(y)$ of Eq.~\eqref{eq:B3} for the same densities, with $\dF(y)$ the excess of right over left probability beyond distance $y$. The areas above and below zero are $I_+$ and $I_-$. The forward part $I_+$ grows with the tails, whereas the backward part $I_-$ stays within one lattice constant of the centre. \textbf{e}, Relative slacks of the cubic bound as functions of the gap $E_g=2m$ for the parameter sets with $\bar R\approx0.5a$ (blue) and $\bar R\approx2a$ (dark grey), with the lattice density ($1-\mathcal R_{\mathrm{lat}}$, squares) and with the smoothed density ($1-\mathcal R_{\mathrm{cg}}$, circles). Numerical values are given in Extended Data Table~\ref{tab:R}.}
\label{fig:saturation}
\end{figure}

A diverging response can approach the transport bound if the backward contribution grows more slowly (Fig.~\ref{fig:saturation}b). Near a single gap minimum $k_0$, write
\begin{equation}
\bm d(q)=vq\,\bm e_1+m\,\bm e_2+\beta_\perp q^2\,\bm e_3+\cdots,\qquad q=k-k_0,
\label{eq:gap_model}
\end{equation}
where $m=E_g/2$, $\bm e_1=\bm d'(k_0)/v$, $\bm e_2=\bm d(k_0)/m$ and $\bm e_3=\bm e_1\times\bm e_2$. The coefficient $\beta_\perp=\bm e_3\cdot\bm d''(k_0)/2$ measures bending out of the plane spanned by the gap and velocity directions; the omitted terms include in-plane curvature. Physically, bending lifts the path of $\hat{\bm d}$ off a great circle, so that the Bloch-state overlaps that build the Wannier density acquire the Berry phase of the lune between the path and the geodesic joining its end points, which skews the density. The vanishing of $\beta_\perp$ alone does not imply a symmetric Wannier density, since higher-order terms and other momenta can contribute. We call the closing generic when $v$ and $\beta_\perp$ approach nonzero limits. The leading contribution to the third cumulant is then
\begin{equation}
\kappa_3\sim-\frac{\beta_\perp}{2\pi m}\qquad(m\to0),
\label{eq:gap_cumulant}
\end{equation}
as derived in Methods.

For the smoothed density, Eq.~\eqref{eq:R} gives $1-\mathcal R_{\mathrm{cg}}=2I_-/(|\kappa_3|+2I_-)$. Bounded backward transport is therefore sufficient for asymptotic tightness,
\begin{equation}
I_-=O(1)\quad\Longrightarrow\quad1-\mathcal R_{\mathrm{cg}}=O(m)\to0\qquad(m\to0).
\label{eq:gap_tightness_condition}
\end{equation}
The slack $2I_-$ itself need not vanish.

We test this condition on the Rice--Mele chain with an additional third-neighbour hopping $t_3$ (Fig.~\ref{fig:saturation}a), which for equally spaced orbitals keeps $\beta_\perp$ nonzero as the gap closes (Methods). For two parameter sets, with mean shift vectors $\bar R\approx0.5a$ and $\bar R\approx2a$, the half gap $m$ runs from $0.1$ to $10^{-4}$ in units of the nearest-neighbour hopping.

The inequalities hold for any density, in the continuum or on a lattice. Only their tightness depends on structure at the lattice scale, which smoothing over one lattice constant removes. For the smoothed density of the set with $\bar R\approx2a$, closing the gap lengthens the tails and leaves the core nearly unchanged (Fig.~\ref{fig:saturation}c). Correspondingly, $I_-$ remains bounded while $|\kappa_3|$ grows approximately as $m^{-1}$ (Fig.~\ref{fig:saturation}d), and $1-\mathcal R_{\mathrm{cg}}$ decreases approximately linearly with $m$ in both sets (Fig.~\ref{fig:saturation}e). With the optical excitation density smoothed in the same way, the excitation-density bound is saturated to within numerical accuracy at every sampled gap (Methods).

Without smoothing, lattice-scale structure can loosen both bounds. For $\bar R\approx0.5a$, $1-\mathcal R_{\mathrm{lat}}$ approaches about $0.1$ over the sampled range (Fig.~\ref{fig:saturation}e), while $1-\mathcal R_{\mathrm{exc}}$ stays between $2\times10^{-5}$ and $6\times10^{-5}$ (Extended Data Table~\ref{tab:R}). For $\bar R\approx2a$, the relative slacks of the lattice and smoothed densities nearly coincide. In a scan of 72 parameter sets, the lattice ratios are likewise close to one when $|\bar R|$ reaches the lattice constant and spread widely when it is much smaller, whereas the smoothed bounds behave as for these two sets except near $\beta_\perp=0$ (Extended Data Fig.~\ref{fig:scan}).

\section*{More bands and higher dimensions}

With more bands, let $v$ label the occupied and $c$ the empty bands, all nondegenerate. The two sum rules become (\SI{4})
\[
\int_0^\infty\!\frac{\sigma_1}{\omega}\,d\omega=\frac{\pi e^2}{\hbar}\,M,\qquad
\int_0^\infty\!\sshift\,d\omega=-\frac{\pi e^3}{\hbar^2}\,S,\qquad
M=\sum_{v,c}\avg{|r_{cv}|^2},\qquad
S=\sum_{v,c}\avg{|r_{cv}|^2R_{cv}},
\]
where $r_{cv}$ and $R_{cv}$ are the interband Berry connection and the shift vector of the transition from $v$ to $c$, and $M=\avg{g}$ with $g$ the quantum metric of the occupied bands.

The dipole-excited state $X|w_v\rangle$ of each occupied MLWF has one component in each empty band. We take the position density of each component, measured from the centre $\bar x_v$ of its Wannier function, and add them all. The sum $\rho(y)$ has total weight $M$ and first moment $S$ (Methods), so the optical excitation density $q_{\mathrm{opt}}(y)=\rho(y)/M$ has mean $S/M$. With its mirror image $\tilde q_{\mathrm{opt}}(y)=q_{\mathrm{opt}}(-y)$,
\begin{equation}
|S|\le\frac M2\,W_1(q_{\mathrm{opt}},\tilde q_{\mathrm{opt}}).
\label{eq:multiband_optical_bound}
\end{equation}
With these sum rules, this is Eq.~\eqref{eq:optical} with $q(y)$ replaced by $q_{\mathrm{opt}}(y)$. For two bands, $\rho(y)=y^2p(y)$ and the bound reduces to $\Bexc$.

In higher dimensions with orthogonal primitive directions, take the current along $x$ and light polarized along $b$. The response is then the integrated shift conductivity $\int_0^\infty\sigma^{x;bb}_{\mathrm{shift}}\,d\omega$. At each transverse momentum $\bm k_\perp$ the crystal is a chain along $x$, to which the one-dimensional construction applies with hybrid Wannier functions, and averaging over $\bm k_\perp$ bounds the response (Methods). For two bands and $b=x$, each slice reduces to $|\kappa_3[p_{\bm k_\perp}]|\le\Bexc[p_{\bm k_\perp}]$, with $p_{\bm k_\perp}(y)$ the hybrid Wannier density.

\section*{Outlook}

Optimal transport provides a common way to express and bound geometric responses. The inequalities rest on one fact that net transport never exceeds gross transport. These bounds complement the quantum Fisher information, a local measure of distinguishability, by retaining information about the spatial distribution of probability. Optical sum rules determine the quantum self-cost at second order and provide experimentally accessible lower bounds on transport costs at third order. We expect the same construction to apply to other nonlinear responses, with higher cumulants and other distributions in place of the third cumulant, and so to give a unified and quantitative view of the responses of quantum materials.

\section*{Methods}

\subsection*{Wannier gauge and the transport bounds}
Let $p_u$ denote the Wannier density in a smooth gauge of the isolated band, with centre $\bar x_u=\avg{A}$. The deviation $b(k)=A(k)-\bar x_u$ of the Berry connection from its mean vanishes for all $k$ exactly when $A(k)$ is constant, that is, in the MLWF gauge. The variance and third cumulant of $p_u$ are
\[
\kappa_2[p_u]=\avg{g}+\avg{b^2},\qquad
\kappa_3[p_u]=\kappa_3+\avg{b^3+3b\,g},
\]
where $\kappa_3$ on the right is the gauge-invariant expression in Eq.~\eqref{eq:cumulants}, which is the third cumulant of the MLWF density (\SI{1}). The correction is odd in $b$, so opposite periodic phase changes from the MLWF give opposite third-cumulant corrections.

At first order a continuous gauge change along the pump shifts the centre path by a fixed lattice vector. The density path and its length $L_1$ can change. Both $\TV$ and $C$ are gauge invariant, and $L_1\ge\TV\ge|C|$ still holds. At second order every pure Wannier state $w_u$ has $\tfrac12D^2(w_u,w_u)=\kappa_2[p_u]=\avg g+\avg{b^2}$. Half the self-cost is therefore at least the optical weight $\avg g$ in every gauge, and the equality in Eq.~\eqref{eq:selfcost} holds if and only if $b(k)=0$ for all $k$, that is, for the MLWF.

At third order Eq.~\eqref{eq:oneline} holds for the density of every gauge, with the cumulant of that density on the left,
\[
|\kappa_3[p_u]|=\big|\kappa_3+\avg{b^3+3b\,g}\big|\le\Tc_3[p_u].
\]
The two-band sum rule~\eqref{eq:sumrules} measures $S=\avg{|r_{cv}|^2R_{cv}}=\kappa_3$. It is gauge invariant and is the third cumulant of the MLWF density, for which $b=0$. The inequality is then the bound $|S|\le\Tc_3$ of Eq.~\eqref{eq:oneline} on the response. For $b\neq0$ the left-hand side is the response only if the correction $\avg{b^3+3b\,g}$ vanishes. In another gauge even the cubic cost can fall below $|S|$ (\SI{1}). The sharper bound behaves in the same way. For $\kappa_2[p_u]>0$ it uses the density $y^2p_u(y)/\kappa_2[p_u]$, with $y=x-\bar x_u$, whose mean is $\kappa_3[p_u]/\kappa_2[p_u]$. For the MLWF, $\kappa_2[p_u]=\avg g$ and $\kappa_3[p_u]=S$ are the quantities in the two sum rules~\eqref{eq:sumrules} and $y^2p(y)$ is the density of $QX|w\rangle$, so the sharper bound gives Eq.~\eqref{eq:optical}.

\subsection*{Net and gross transport on the line}
The transport inequalities of this work rest on one observation, that net transport never exceeds gross transport.

\textbf{(i) Means.} Measure the displacement of the mass moved from $x$ to $y$ with a ruler $\varphi$, as $\varphi(y)-\varphi(x)$. Its mean, $\iint[\varphi(y)-\varphi(x)]\,\pi(x,y)\,dx\,dy=\int\varphi(x)\,[\nu(x)-\mu(x)]\,dx$, is fixed by the marginals and is the same for every plan. The absolute value of an integral is at most the integral of the absolute value, and the result may be minimized over plans:
\begin{equation}
\Big|\int\varphi(x)\,[\nu(x)-\mu(x)]\,dx\Big|\;\le\;\min_\pi\iint|\varphi(y)-\varphi(x)|\,\pi(x,y)\,dx\,dy=\Tc_{|\varphi(x)-\varphi(y)|}(\mu,\nu).
\label{eq:fact1}
\end{equation}
For $\varphi(x)=x$, a difference of means never exceeds $W_1$. Equation~\eqref{eq:fact1} is the elementary half of the Kantorovich--Rubinstein duality \cite{villani_optimal_2009}; the duality itself is not used.

\textbf{(ii) Cuts.} Mass moved from $x$ to $y$ crosses every cut $c$ between them. Let
\[
\pi_\rightarrow(c)=\iint_{x\le c<y}\pi(x,y)\,dx\,dy,\qquad
\pi_\leftarrow(c)=\iint_{y\le c<x}\pi(x,y)\,dx\,dy
\]
be the masses that a plan carries across $c$ to the right and to the left. The cost of a plan is the mass that crosses each cut, in either direction, summed over the cuts:
\begin{equation}
\iint|y-x|\,\pi(x,y)\,dx\,dy=\int\big[\pi_\rightarrow(c)+\pi_\leftarrow(c)\big]\,dc.
\label{eq:cuts}
\end{equation}
The net mass that crosses a cut to the right is the same for every plan,
\begin{equation}
\pi_\rightarrow(c)-\pi_\leftarrow(c)=\iint_{x\le c}\pi\,dx\,dy-\iint_{y\le c}\pi\,dx\,dy=F_\mu(c)-F_\nu(c),
\label{eq:netcut}
\end{equation}
with $F_\mu(c)=\int_{-\infty}^{c}\mu(x)\,dx$ the cumulative distribution. Hence every plan costs at least $\int|F_\mu-F_\nu|\,dc$. The quantile plan $X=F_\mu^{-1}(U)$, $Y=F_\nu^{-1}(U)$, with $U$ uniform on $[0,1]$, attains this value, because it crosses each cut in one direction only. Where $F_\mu(c)\ge F_\nu(c)$, $Y\le c$ implies $U\le F_\nu(c)\le F_\mu(c)$ and hence $X\le c$. Therefore
\begin{equation}
W_1(\mu,\nu)=\int|F_\mu(x)-F_\nu(x)|\,dx,
\label{eq:fact2}
\end{equation}
and a plan is optimal if and only if almost every cut is crossed in one direction only. An increasing function $\varphi$ preserves the order of points, hence the masses on the two sides of a cut, and gives the cut at $x$ the weight $\varphi'(x)\,dx$; this is Eq.~\eqref{eq:1d}. The same formulas hold for nonnegative densities that are not normalized, provided their total weights are equal.

\textbf{(iii) Flows.} If $\partial_tp_t(x)+\partial_xj(x,t)=0$ and $j(x,t)\to0$ for $x\to-\infty$, then $\partial_tF_t(x)=-j(x,t)$, so the current is the rate at which mass crosses the cut at $x$. By Eq.~\eqref{eq:fact2}, $W_1(p_t,p_{t+dt})=dt\int|j(x,t)|\,dx$, while the centre moves at $d\bar x/dt=\int j(x,t)\,dx$.

\subsection*{First order: transport length}
\textbf{Geometric flow.} For each $t$ let $p_t(x)$ be the MLWF density of the instantaneous Hamiltonian, $F_t(x)$ its cumulative distribution and $\bar x(t)$ its centre, followed continuously. Every family of densities on the line obeys a continuity equation with $j(x,t):=-\partial_tF_t(x)$. This $j(x,t)$ is the geometric flow of the curve $t\mapsto p_t$; in general it is not the current of an electron that evolves in time.

\textbf{Proof of Eqs.~\eqref{eq:L1} and \eqref{eq:backflow}.} By fact (iii), $L_1=\int dt\int dx\,|j(x,t)|$ and $\TV=\int dt\,|\!\int dx\,j(x,t)|$. Gross against net at each time gives $L_1\ge\TV$, and $\TV\ge|\bar x(T)-\bar x(0)|=|C|$. With $j_\pm(x,t)=\max(\pm j(x,t),0)$ and $A_\pm(t)=\int j_\pm(x,t)\,dx$, one has $\int|j(x,t)|\,dx-|\!\int j(x,t)\,dx|=A_++A_--|A_+-A_-|=2\min(A_+,A_-)$, which is Eq.~\eqref{eq:backflow}. Hence $L_1=\TV$ if and only if $j(\cdot,t)$ has one sign at each $t$, and $\TV=|C|$ if and only if the centre never turns back.

\subsection*{Speed limit for pumping}
Consider a chain with nearest-neighbour hopping amplitudes $t_b(t)$ on the bonds $b$, of lengths $\Delta x_b$ in units of the lattice constant. The particle current through bond $b$ is $J_b=(2/\hbar)\,\mathrm{Im}[t_b\langle c^\dagger_{b+1}c_b\rangle]$, with $c_b$ the annihilation operator on the site to the left of the bond. The number of particles pumped through a unit cell in the time $T$ is $Q_T=\int_0^T\!dt\sum_{b}\Delta x_bJ_b$, with the sum over the bonds of one unit cell. The site occupations $n_b$ limit the bond coherences, $|\langle c^\dagger_{b+1}c_b\rangle|\le\sqrt{n_bn_{b+1}}$, so that a lattice-periodic state with one particle per unit cell satisfies
\[
|Q_T|\le\int_0^T\!v^{*}(t)\,dt,\qquad v^{*}(t)=\max_b\frac{2|t_b(t)|\,\Delta x_b}{\hbar}.
\]
This holds for the actual time-evolved state at any driving speed, whereas Eq.~\eqref{eq:L1} concerns the instantaneous ground states. With $v_{\max}=\max_tv^{*}(t)$, a cycle with $Q_T=C$ requires $T\ge|C|/v_{\max}$. If the pumped particle number differs from $C$ by at most $\varepsilon$, the bound is $T\ge\max(|C|-\varepsilon,0)/v_{\max}$ (\SI{2}).

\subsection*{Second order: the self-cost}
A classical transport plan is a joint distribution of two positions whose marginals are the two densities. Quantum optimal transport \cite{de_palma_quantum_2021} keeps this structure but prescribes the two states and not only their position densities. A coupling of states $\rho$ and $\sigma$ on a Hilbert space $\mathcal H$ is a joint state $\Pi$ on $\mathcal H\otimes\mathcal H^*$ with marginals $\sigma$ on $\mathcal H$ and $\rho^T$ on $\mathcal H^*$. With the position as the only quadrature, its cost is the mean squared separation of the two positions, $\Tr[\Pi\,(X\otimes1-1\otimes X^T)^2]$, and $D^2(\rho,\sigma)$ is the infimum of the cost over couplings. Prescribing the states restricts the couplings, which is what makes the self-cost of a pure state nonzero. The space $\mathcal H^*$ is the dual space, the space of bras, and the transpose is taken in the position basis, $\langle x|\rho^T|x'\rangle=\langle x'|\rho|x\rangle$. It leaves the position density $\langle x|\rho|x\rangle$ unchanged, and $X^T=X$. With these conventions the couplings correspond to the quantum channels on the support of $\rho$ that take $\rho$ to $\sigma$ \cite{de_palma_quantum_2021}, so that a coupling describes a physical operation. The channel that does nothing corresponds to the canonical purification of $\rho$, whose marginals are $\rho$ and $\rho^T$, which is the origin of the transpose.

\textbf{Pure state.} A pure state cannot be correlated with a second system. If the marginal on $\mathcal H$ is $\rho_w=|w\rangle\langle w|$, positivity restricts the support of $\Pi$ to $\operatorname{span}\{w\}\otimes\mathcal H^*$, so $\Pi$ is the product of $\rho_w$ and the other marginal. For transport of $w$ onto itself the other marginal is $\rho_w^T$, and the only coupling is $\rho_w\otimes\rho_w^T$. The two positions are therefore independent draws from $p(x)$, with joint distribution $p(x)p(x')$, giving
\begin{equation}
D^2(w,w)=\E\big[(X-X')^2\big]=2\big(\E[X^2]-\E[X]^2\big)=2\kappa_2=2\avg g
\label{eq:selfcost_pure}
\end{equation}
for the MLWF. Purity fixes the coupling and hence the self-cost, and no minimization remains.

\textbf{Relation to classical transport.} The operators $X\otimes1$ and $1\otimes X^T$ commute, so measuring both positions in a quantum coupling gives a classical coupling of the two position densities with the same cost. Quantum and classical transport therefore differ only in the joint position distributions that they allow. For a self-coupling $\pi$ of a density $p(x)$ with variance $V$, half the cost is
\[
\tfrac12\,\E_\pi[(X-X')^2]=V-\operatorname{Cov}_\pi(X,X').
\]
Classical transport allows every $\pi$, including the plan $X'=X$ that pairs each position with itself. Its covariance is $V$, so the classical self-cost is zero whatever the spread. A pure state allows only the product coupling, in which the two positions are independent. The covariance is then zero and half the self-cost is $V$, as in Eq.~\eqref{eq:selfcost_pure}.

The quantum self-cost therefore depends on the state and not only on its density. For a lattice state diagonal in the position basis, write $\rho=\sum_j p_j P_j$ with $P_j=|j\rangle\langle j|$ and $X|j\rangle=x_j|j\rangle$. The coupling $\sum_j p_j P_j\otimes P_j^T$ has marginals $\rho$ and $\rho^T$. It pairs each $x_j$ with itself and attains $D^2(\rho,\rho)=0$, even for a distribution with positive variance. More generally, in finite dimensions the position-only self-cost is $D^2(\rho,\rho)=2I_{\mathrm{WY}}(\rho,X)$, where $I_{\mathrm{WY}}=-\tfrac12\Tr\big([X,\sqrt{\rho}]^2\big)$ is the Wigner--Yanase skew information \cite{de_palma_quantum_2021}. It is the variance for a pure state and zero for a state that commutes with $X$, so the self-cost measures the quantum part of the position spread. Classical quadratic transport of $p(x)$ to a point at its mean costs $V$ for every state with this density, pure or mixed, and does not separate this part.

\textbf{Quantum transport at first and third order.} The first- and third-order bounds use classical transport, because quantum transport of the pure Wannier states is weaker there. Two pure states $w$ and $v$ allow only the product coupling, whatever the cost, and nothing is left to minimize. With position means $\bar x_w,\bar x_v$ and variances $V_w,V_v$, the independence of the two positions gives the quadratic cost
\[
D^2(w,v)=V_w+V_v+(\bar x_w-\bar x_v)^2 .
\]
At first order, neighbouring states of a smooth pump have $D^2(w_t,w_{t+\delta t})\to 2V_{w_t}$ as $\delta t\to0$, so the sum of $D$ over the steps of a cycle grows with their number and defines no path length. The linear cost gives the same conclusion, because the mean separation $\E|X-X'|$ of two independent positions does not vanish either. Subtracting half of each self-cost leaves $D^2(w_t,w_{t+\delta t})-V_{w_t}-V_{w_{t+\delta t}}=[\bar x(t+\delta t)-\bar x(t)]^2$, whose square roots add up to $\TV$ as $\delta t\to0$. The quantum cost therefore recovers $\TV\ge|C|$, which involves the centre alone, but not $L_1\ge\TV$ or the backflow of Eq.~\eqref{eq:backflow}, which need $W_1$ of the densities. At third order, the reflection $\tilde w$ of the MLWF $w$ about $\bar x_w$ has the same mean and variance, so $D^2(w,\tilde w)=2\kappa_2=D^2(w,w)$ for any third cumulant, and the quadratic cost cannot detect the asymmetry. On a lattice the state and its reflected copy can be represented on the union of their position supports. With the cubic cost of Eq.~\eqref{eq:oneline}, the product coupling pairs $Y$ with $z=-Y'$, where $Y'$ is an independent copy of $Y$. The mass moved from $Y$ to $z$ then costs $|Y^3-z^3|=|Y^3+Y'^3|$. This coupling is one of the plans in Eq.~\eqref{eq:oneline}, so $|\kappa_3|\le\Tc_3\le\tfrac12\,\E|Y^3+Y'^3|$. Independent pairing also moves the part common to $p(y)$ and $\tilde p(y)$. This quantum bound is therefore weaker than $\Tc_3$ whenever the spread is nonzero, and it stays positive for a symmetric density with nonzero spread, for which $\kappa_3=\Tc_3=0$.

\subsection*{Third order: the bound and its sharper form}
Throughout, $Y=X-\bar x$ has distribution $p(y)$ with $\E|Y|^3<\infty$, $\tilde p(y)=p(-y)$ is the distribution of $-Y$, and $\Tc:=\Tc_{|y^3-z^3|}$.

\textbf{Bound, Eq.~\eqref{eq:oneline}.} This is fact (i) with the ruler $\varphi(y)=y^3$. For every plan from $p(y)$ to $\tilde p(y)$ the net displacement is $\iint(y^3-z^3)\,\pi(y,z)\,dy\,dz=\E[Y^3]-\E[(-Y)^3]=2\kappa_3$. It is at most the gross displacement $\iint|y^3-z^3|\,\pi(y,z)\,dy\,dz$, which may be minimized over plans.

\textbf{Cuts, Eq.~\eqref{eq:B3}.} Let $F$ and $\tilde F$ be the cumulative distributions of $p(y)$ and $\tilde p(y)$, and $\dF:=\tilde F-F$. For $y>0$, $\dF(y)=[1-\mathrm{Pr}(Y<-y)]-[1-\mathrm{Pr}(Y>y)]=\mathrm{Pr}(Y>y)-\mathrm{Pr}(Y<-y)$, and in the same way $\dF(-y)=\dF(y)$ for almost every $y$. By Eq.~\eqref{eq:netcut}, every plan from $p(y)$ to $\tilde p(y)$ carries the net mass $\dF(y)$ to the left across each of the two cuts at $\pm y$ (to the right where $\dF<0$), and an optimal plan carries nothing the other way. In the coordinate $y^3$ a cut has the width $3y^2dy$. Counting the net crossings gives $2\kappa_3=2\int_0^\infty3y^2\dF\,dy$, and Eq.~\eqref{eq:1d} gives $\Tc(p,\tilde p)=2\Tc_3=2\int_0^\infty3y^2|\dF|\,dy$.

\textbf{No equality.} With the ruler $y$ instead of $y^3$, the net displacement between $p(y)$ and $\tilde p(y)$ is $\E[Y]-\E[-Y]=0$, that is, $\int_0^\infty \dF\,dy=0$. Unless $\dF\equiv0$, some cuts are crossed to the left and others to the right, so $I_->0$ and $|\kappa_3|<\Tc_3$ whenever $\kappa_3\neq0$.

\textbf{Nearest symmetric distribution.} For every distribution $s$ that is symmetric about the Wannier centre, $|\kappa_3|\le\Tc(p,s)$, and $\min_s\Tc(p,s)=\Tc_3$.

\pf\ The inequality is fact (i) with $\varphi(y)=y^3$, because $\E_s[Y^3]=0$. $\Tc$ is $W_1$ in the coordinate $y^3$, so it obeys the triangle inequality, and it does not change when both distributions are reflected. Hence $\Tc(p,\tilde p)\le\Tc(p,s)+\Tc(s,\tilde p)=2\Tc(p,s)$. For the equality, let $(Y_1,Y_2)=(F^{-1}(U),-F^{-1}(1-U))$ be the quantile plan from $p(y)$ to $\tilde p(y)$ and define $M$ by $M^3=\tfrac12(Y_1^3+Y_2^3)$. The exchange $U\to1-U$ maps $M$ to $-M$, so the distribution $s_0$ of $M$ is symmetric, and $\Tc(p,s_0)\le\E|Y_1^3-M^3|=\tfrac12\E|Y_1^3-Y_2^3|=\Tc_3$. \qed

Thus $\Tc_3$ is the distance from $p(y)$ to the nearest distribution that is symmetric about the Wannier centre.

\textbf{Optical excitation density.} For one occupied and one empty band in the MLWF gauge, $A_v(k)=\bar x$ implies $\langle w_R|X|w_0\rangle=\bar x\,\delta_{R0}$. Thus, with $Q$ the projector onto the empty band, $QX|w\rangle=(X-\bar x)|w\rangle$. Its position density is $y^2p(y)$ and its squared norm is $\kappa_2$. The optical excitation density $q(y)=y^2p(y)/\kappa_2$ therefore has mean $\kappa_3/\kappa_2$. Reflection is about the original Wannier centre, $\tilde q(y)=q(-y)$. The mean-displacement inequality gives $|\kappa_3|\le(\kappa_2/2)\,W_1(q,\tilde q)=\Bexc$. With several empty bands, $y^2p(y)$ is the density of the sum of the components $\chi_{cv}$ defined below, whereas the optical excitation density for several bands adds the densities of the components.

\textbf{Second inequality of Eq.~\eqref{eq:Bexc}.} Let $\dF_p$ and $\dF_q$ be the function $\dF$ of Eq.~\eqref{eq:B3} for $p(y)$ and for $q(y)$. Equation~\eqref{eq:1d} with $\varphi(y)=y$ gives $W_1(q,\tilde q)=2\int_0^\infty|\dF_q|\,dy$, so that $\Bexc=\kappa_2\int_0^\infty|\dF_q(y)|\,dy$. For $y>0$, $\kappa_2\,\dF_q(y)$ is the weight of $t^2p(t)$ beyond $y$ on the right minus that on the left. Since $p(t)-p(-t)=-\dF_p'(t)$, an integration by parts gives
\[
\kappa_2\,\dF_q(y)=\int_y^\infty t^2\,[p(t)-p(-t)]\,dt=y^2\,\dF_p(y)+\int_y^\infty2t\,\dF_p(t)\,dt .
\]
We take the absolute value, integrate over $y$ and exchange the order of integration in the last term, $\int_0^\infty dy\int_y^\infty2t\,|\dF_p(t)|\,dt=\int_0^\infty2t^2\,|\dF_p(t)|\,dt$. This gives
\[
\Bexc\le\int_0^\infty y^2\,|\dF_p|\,dy+\int_0^\infty2t^2\,|\dF_p|\,dt=\int_0^\infty3y^2\,|\dF_p|\,dy=\Tc_3 .
\]
Equality would require $\dF_p$ to have one sign, which is impossible for $\kappa_3\neq0$. In contrast, $\dF_q$ can have one sign, and then $|\kappa_3|=\Bexc$.

\subsection*{Third cumulant near a gap closing}
For $H=\bm d(k)\cdot\bm\sigma$ the third cumulant is $\kappa_3=\tfrac14\avg{\bm d\cdot(\bm d'\times\bm d'')/|\bm d|^3}$, with primes denoting derivatives with respect to $k$. At $k_0$, Eq.~\eqref{eq:gap_model} gives $\bm d=m\bm e_2$ and $\bm d'=v\bm e_1$, so that $\bm d\cdot(\bm d'\times\bm d'')=-mv\,\bm e_3\cdot\bm d''=-2vm\beta_\perp$, and in-plane curvature does not contribute. Near $k_0$ the triple product keeps this value to leading order, and $|\bm d|^2\simeq m^2+v^2q^2$. The integrand is concentrated in the region $|q|\lesssim m/v$, and $\int_{-\infty}^{\infty}(m^2+v^2q^2)^{-3/2}\,dq=2/(m^2v)$ gives
\[
\kappa_3\simeq\frac14\cdot\frac{1}{2\pi}\cdot(-2vm\beta_\perp)\cdot\frac{2}{m^2v}=-\frac{\beta_\perp}{2\pi m},
\]
which is Eq.~\eqref{eq:gap_cumulant}. The same expansion gives $\kappa_2\simeq v/(16m)$.

\subsection*{Models and numerical evaluation}
We use tight-binding models with orbital $\alpha$ of cell $R$ at $R+\tau_\alpha$ and Bloch functions $\psi_k(R,\alpha)=e^{ik(R+\tau_\alpha)}u_\alpha(k)$. In Eq.~\eqref{eq:ot} the lattice density is a sum of delta functions at these positions, and the coupling $\pi(x,y)$ can likewise be singular, as when each point is matched to one point. The MLWF gauge is the one with constant Berry connection. We start from analytical two-band eigenvectors that are smooth in $k$ and periodic up to the orbital phases $e^{-ik\tau_\alpha}$, evaluate their Berry connection analytically and remove its $k$-dependent part by Fourier integration (spectral gauge fixing). A Fourier transform on $N_k$ momentum points then gives the Wannier amplitudes. We evaluate the third cumulant and transport costs from the Wannier density using Eqs.~\eqref{eq:B3} and \eqref{eq:Bexc}. For a lattice density the cumulative distributions are piecewise constant, and after smoothing piecewise linear, so the integrals are evaluated exactly between successive breakpoints. The excitation cost is evaluated directly from the unnormalized optical excitation density $\rho(y)=y^2p(y)$ of the lattice density,
\[
\Bexc=\int_0^\infty\Big|\int_y^\infty\big[\rho(t)-\rho(-t)\big]\,dt\Big|\,dy .
\]

For the gap-closing calculations, we also convolve the density with a uniform distribution on $[-a/2,a/2]$. This preserves the third cumulant. We compare the saturation ratios of the smoothed and lattice densities and evaluate $I_-$ from the negative part of $\operatorname{sgn}(\kappa_3)\,\dF$ (\SI{3}). We smooth the optical excitation density in the same way and write $q_{\mathrm{cg}}(y)$ for the result. The convolution preserves the mean of $q(y)$, so that $(\kappa_2/2)\,W_1(q_{\mathrm{cg}},\tilde q_{\mathrm{cg}})$ is again an upper bound on $|\kappa_3|$. It is never larger than $\Bexc$, because $W_1$ does not increase when two densities are convolved with the same distribution. We write $\mathcal R^{\mathrm{cg}}_{\mathrm{exc}}$ for its saturation ratio.

The model is the Rice--Mele chain, with two orbitals $A$ and $B$ per unit cell, and an additional third-neighbour hopping $t_3$. Energies are in units of the mean nearest-neighbour hopping. With orbital positions $\tau_A=0$ and $\tau_B$, its off-diagonal matrix element is
\[
H_{AB}(k)=e^{ik\tau_B}\big[(1+\delta)+(1-\delta)e^{-ik}+t_3e^{ik}\big],
\]
and $H_{AA}=-H_{BB}=\Delta$, where $\delta$ is the dimerization and $\Delta$ the staggered potential. We set $\delta=t_3/2+(m/2)\sin\theta$ and $\Delta=m\cos\theta$. The gap, at $k=\pi$, is then $E_g=2m$, with the off-diagonal part $m\sin\theta$ and the staggered part $m\cos\theta$. The angle $\theta$ thus sets how the gap is divided between dimerization and staggered potential. For the parameter sets with $\tau_B=1/2$, $v=1-3t_3/2$ and $\beta_\perp=-t_3\cos\theta+(m/16)\sin2\theta$. The two sets of Fig.~\ref{fig:saturation}, with $\bar R\approx0.5a$ and $\bar R\approx2a$, have $(t_3,\theta)=(0.2,\pi/4)$ and $(0.4,\pi/6)$, both with $\tau_B=1/2$, and their gap dependence is given in Extended Data Table~\ref{tab:R}. We use $N_k=2^{16}$ for $m\ge0.003$ and $N_k=2^{20}$ for $m\le0.001$.

To separate the role of lattice-scale structure, we evaluate the four saturation ratios at $m=0.001$ for the 72 parameter sets with $t_3=\pm0.1,\pm0.2,\pm0.3,\pm0.4$, $\theta=\pi/6,\pi/4,\pi/3$ and $\tau_B=0.3,0.5,0.7$ (Extended Data Fig.~\ref{fig:scan}). In all of them the gap minimum is at $k=\pi$. For the smoothed densities, 69 sets behave as the two sets of Fig.~\ref{fig:saturation} do. They have $\mathcal R_{\mathrm{cg}}\ge0.99$, and their smoothed excitation cost equals $|\kappa_3|$ to within numerical accuracy. This equality is a numerical observation and not an analytic result. The other three sets, with $t_3=-0.3$ and $\tau_B=0.3$, have $|\beta_\perp|<0.01$ and are close to the non-generic case. For the lattice densities, $\mathcal R_{\mathrm{lat}}$ ranges down to $0.02$ and $\mathcal R_{\mathrm{exc}}$ down to $0.06$. Both are close to one when the mean shift vector reaches the lattice constant, with $\mathcal R_{\mathrm{exc}}\ge0.999$ in all 35 sets with $|\bar R|\ge a/2$, and they spread widely for smaller $|\bar R|$. Extended Data Table~\ref{tab:models} lists four of the sets, which have both signs of $\kappa_3$ and $|\bar R|$ from $0.26a$ to $2.2a$ and include the two of Fig.~\ref{fig:saturation}.

\subsection*{Optical excitation density for several bands and in higher dimensions}
For occupied band $v$ let $|w_v\rangle$ be its MLWF, with centre $\bar x_v$, and let $\chi_{cv}=Q_cX|w_v\rangle$ be the component of its dipole-excited state in empty band $c$, with $Q_c$ the projector onto that band. Multiplication by the position $R+\tau_\alpha$ acts on the Wannier function as $i\partial_k$ on $u_v$, and $i|\partial_ku_v\rangle$ has the component $r_{cv}=i\langle u_c|\partial_ku_v\rangle$ along $|u_c\rangle$. Hence
\[
\chi_{cv}(R,\alpha)=\int_0^{2\pi}\!\frac{dk}{2\pi}\,e^{ik(R+\tau_\alpha)}\,r_{cv}(k)\,u_{c,\alpha}(k),\qquad\langle\chi_{cv}|\chi_{cv}\rangle=\avg{|r_{cv}|^2}.
\]
For a state $\psi$ of this form with a general amplitude $f(k)$ in place of $r_{cv}(k)$, the same step gives $\langle\psi|X|\psi\rangle=\avg{f^*(i\partial_k+A_c)f}$, with $A_c=i\langle u_c|\partial_ku_c\rangle$. With $r_{cv}=|r_{cv}|e^{-i\phi_{cv}}$ this is $\langle\chi_{cv}|X|\chi_{cv}\rangle=\avg{|r_{cv}|^2(\partial_k\phi_{cv}+A_c)}$, because the term $i|r_{cv}|\partial_k|r_{cv}|$ averages to zero. In the MLWF gauge of the occupied band, $A_v(k)=\bar x_v$, the position measured from the Wannier centre is therefore
\[
\langle\chi_{cv}|X-\bar x_v|\chi_{cv}\rangle=\avg{|r_{cv}|^2\,(\partial_k\phi_{cv}+A_c-A_v)}=\avg{|r_{cv}|^2R_{cv}},
\]
since $R_{cv}=\partial_k\phi_{cv}+A_c-A_v$ is the shift vector. The dipole-weighted mean shift vector is thus the displacement of the excited component from the Wannier centre it came from. With $|\chi_{cv}(x)|^2$ the position density of $\chi_{cv}$, the density used in the main text is
\[
\rho(y)=\sum_{v,c}\big|\chi_{cv}(\bar x_v+y)\big|^2,\qquad\int\rho(y)\,dy=M,\qquad\int y\,\rho(y)\,dy=S.
\]
The densities of the components are added, not their amplitudes, and $\sum_c|\chi_{cv}|^2$ generally differs from $|\sum_c\chi_{cv}|^2$.

In higher dimensions we take orthogonal primitive directions and one occupied band, and write $\int_0^\infty\sigma^{x;bb}_{\mathrm{shift}}\,d\omega=-(\pi e^3/\hbar^2)\,S^{xbb}$ for the current along the primitive direction $x$ and light polarized along $b$. At fixed transverse momentum $\bm k_\perp$ the construction is repeated with the hybrid Wannier function along $x$ and with $r^{b}_{cv}=i\langle u_c|\partial_{k_b}u_v\rangle$ in place of $r_{cv}$. It gives an optical excitation density $q^{\,b}_{\bm k_\perp}(y)$ and its optical weight $M^b(\bm k_\perp)$, the average of $\sum_c|r^{b}_{cv}|^2$ over $k_x$. The one-dimensional bound at each $\bm k_\perp$, averaged over the transverse Brillouin zone, gives
\[
|S^{xbb}|\le\frac12\,\Big\langle M^b(\bm k_\perp)\,W_1\big(q^{\,b}_{\bm k_\perp},\tilde q^{\,b}_{\bm k_\perp}\big)\Big\rangle_{\bm k_\perp}.
\]

\section*{Data availability}
No experimental data were generated in this study. The numerical data that support the findings are available from the corresponding author upon reasonable request.

\section*{Code availability}
The codes used for the numerical checks are available from the corresponding author upon reasonable request.

\section*{Use of a large language model}
Claude (Anthropic) was used to assist with theoretical discussions,  literature searches, the drafting and editing of the manuscript, and the preparation of the numerical code and figures. The authors checked all derivations, numerical results, and text, and take full responsibility for the content.

\begingroup
\renewcommand{\bibfont}{\small}
\def\urlprefix\url#1.{}
\bibliographystyle{naturemag}
\bibliography{OT_bound}
\endgroup

\section*{Acknowledgements}
We thank Sosuke Ito, Takahiro Sagawa, Shuichi Murakami, and Takahiro Morimoto for fruitful discussions. D.K. was supported by JST SPRING, Grant No.~JPMJSP2108, Forefront Physics and Mathematics program to drive transformation (FoPM), ANRI Fellowship, RIKEN Junior Research Associate Program, and MEXT Initiative to Establish Next-generation Novel Integrated Circuits Centers (X-NICS), Grant No.~JPJ011438.
N.N. was supported by JSPS KAKENHI Grant Numbers 24H00197, 24H02231 and 24K00583.
N.N. was supported by the RIKEN TRIP initiative.

\section*{Author contributions}
D.K. conceived the project, derived the results and performed the numerical calculations. N.N. supervised the project. Both authors discussed the results and wrote the manuscript.

\section*{Competing interests}
The authors declare no competing interests.

\section*{Additional information}
\textbf{Supplementary information} is available for this paper (Supplementary Sections 1--4). \textbf{Correspondence and requests for materials} should be addressed to Daemo Kang.

\clearpage
\section*{Extended Data}
\setcounter{table}{0}
\renewcommand{\tablename}{Extended Data Table}
\setcounter{figure}{0}
\renewcommand{\figurename}{Extended Data Fig.}

\begin{figure}[ht]
\centering
\includegraphics[width=\textwidth]{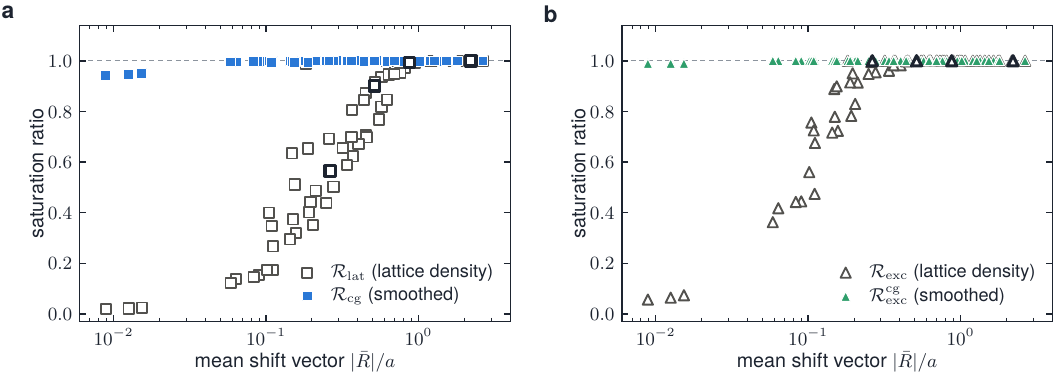}
\caption{\textbf{Tightness of the bounds and lattice-scale structure.} Saturation ratios at $m=0.001$ for 72 parameter sets of the Rice--Mele chain with third-neighbour hopping ($t_3=\pm0.1$ to $\pm0.4$, $\theta=\pi/6$, $\pi/4$, $\pi/3$ and $\tau_B=0.3$, $0.5$, $0.7$), as functions of the mean shift vector $|\bar R|$. \textbf{a}, Cubic bound with the lattice density ($\mathcal R_{\mathrm{lat}}$) and with the smoothed density ($\mathcal R_{\mathrm{cg}}$). \textbf{b}, Excitation-density bound with the lattice density ($\mathcal R_{\mathrm{exc}}$) and with the optical excitation density smoothed over one lattice constant ($\mathcal R^{\mathrm{cg}}_{\mathrm{exc}}$). The four sets of Extended Data Table~\ref{tab:models} are drawn with heavy outlines. The three sets with $|\bar R|<0.02a$ have $|\beta_\perp|<0.01$ and are close to the non-generic case.}
\label{fig:scan}
\end{figure}

\begin{table}[ht]
\centering\small
\begin{tabular}{@{}ccccccccc@{}}
\toprule
$\bar R$ & $t_3$ & $\theta$ & $\tau_B$ & $\kappa_3$ & $\mathcal R_{\mathrm{lat}}$ & $\mathcal R_{\mathrm{exc}}$ & $\mathcal R_{\mathrm{cg}}$ & $\mathcal R^{\mathrm{cg}}_{\mathrm{exc}}$\\
\midrule
$-0.263$ & $-0.3$ & $\pi/3$ & 0.5 & $-23.885$ & 0.564693 & 0.999955 & 0.999579 & 1.000000$^{\ast}$\\
$0.514$ & $+0.2$ & $\pi/4$ & 0.5 & $22.491$ & 0.901007 & 0.999980 & 0.999256 & 1.000000$^{\ast}$\\
$0.875$ & $+0.2$ & $\pi/4$ & 0.3 & $38.233$ & 0.993297 & 1.000000$^{\ast}$ & 0.999681 & 1.000000$^{\ast}$\\
$2.206$ & $+0.4$ & $\pi/6$ & 0.5 & $55.046$ & 0.999346 & 1.000000$^{\ast}$ & 0.999369 & 1.000000$^{\ast}$\\
\bottomrule
\end{tabular}
\caption{\textbf{Four parameter sets of the scan at $m=0.001$.} Parameter sets of the Rice--Mele chain with third-neighbour hopping $t_3$ (Methods), ordered by the mean shift vector $\bar R=\kappa_3/\kappa_2$, which is given in units of $a$. The sets with $\bar R=0.514$ and $\bar R=2.206$ are the two sets of Fig.~\ref{fig:saturation}. The angle $\theta$ sets how the gap is divided between dimerization and staggered potential, and $\tau_B$ is the position of orbital $B$. The third cumulant $\kappa_3$ is in units of $a^3$. The saturation ratios are those of the cubic bound and of the excitation-density bound, for the lattice densities ($\mathcal R_{\mathrm{lat}}$, $\mathcal R_{\mathrm{exc}}$) and for the densities smoothed over one lattice constant ($\mathcal R_{\mathrm{cg}}$, $\mathcal R^{\mathrm{cg}}_{\mathrm{exc}}$). $^{\ast}$No backward contribution was found. The cost and the response agree to within numerical precision, which is a numerical observation and not an analytic proof of equality.}
\label{tab:models}
\end{table}

\begin{table}[ht]
\centering\small
\begin{tabular}{@{}ccccccc@{}}
\toprule
$m$ & $\kappa_3$ & $\Tc_3[p_{\mathrm{cg}}]$ & $I_-[p_{\mathrm{cg}}]$ & $1-\mathcal R_{\mathrm{cg}}$ & $1-\mathcal R_{\mathrm{lat}}$ & $1-\mathcal R_{\mathrm{exc}}$\\
\midrule
\multicolumn{7}{@{}l}{$\bar R\approx0.5a$ ($t_3=0.2$, $\theta=\pi/4$, $\tau_B=1/2$)}\\
0.1 & 0.1949 & 0.2127 & 0.00889 & 0.0836 & 0.162 & $6.00\times10^{-5}$\\
0.03 & 0.7264 & 0.7438 & 0.00868 & 0.0233 & 0.111 & $3.42\times10^{-5}$\\
0.01 & 2.2308 & 2.2479 & 0.00854 & 0.00760 & 0.101 & $2.50\times10^{-5}$\\
0.003 & 7.4848 & 7.5017 & 0.00843 & 0.00225 & 0.0992 & $2.15\times10^{-5}$\\
0.001 & 22.491 & 22.508 & 0.00837 & 0.000744 & 0.0990 & $2.03\times10^{-5}$\\
0.0003 & 75.010 & 75.026 & 0.00834 & 0.000222 & 0.0989 & $1.99\times10^{-5}$\\
0.0001 & 225.06 & 225.08 & 0.00833 & $7.41\times10^{-5}$ & 0.0989 & $1.97\times10^{-5}$\\
\midrule
\multicolumn{7}{@{}l}{$\bar R\approx2a$ ($t_3=0.4$, $\theta=\pi/6$, $\tau_B=1/2$)}\\
0.1 & 0.3870 & 0.4115 & 0.01228 & 0.0597 & 0.0723 & $0^{\ast}$\\
0.03 & 1.6828 & 1.7141 & 0.01565 & 0.0183 & 0.0197 & $0^{\ast}$\\
0.01 & 5.3892 & 5.4235 & 0.01712 & 0.00631 & 0.00652 & $0^{\ast}$\\
0.003 & 18.279 & 18.314 & 0.01741 & 0.00190 & 0.00196 & $0^{\ast}$\\
0.001 & 55.046 & 55.081 & 0.01737 & 0.000631 & 0.000654 & $0^{\ast}$\\
0.0003 & 183.70 & 183.73 & 0.01731 & 0.000188 & 0.000196 & $0^{\ast}$\\
0.0001 & 551.25 & 551.28 & 0.01728 & $6.27\times10^{-5}$ & $6.55\times10^{-5}$ & $0^{\ast}$\\
\bottomrule
\end{tabular}
\caption{\textbf{Gap dependence for the two parameter sets of Fig.~\ref{fig:saturation}.} Third cumulant, cubic transport cost and backward contribution of the smoothed density, and the relative slacks, as functions of the half gap $m$. The slacks $1-\mathcal R_{\mathrm{cg}}$ and $1-\mathcal R_{\mathrm{lat}}$ are plotted in Fig.~\ref{fig:saturation}e. In both sets the backward contribution $I_-$ remains bounded while the response grows, and $1-\mathcal R_{\mathrm{cg}}$ decreases approximately linearly with $m$. The slack of the lattice density levels off for $\bar R\approx0.5a$ and stays close to that of the smoothed density for $\bar R\approx2a$. The slack of the excitation-density bound, $1-\mathcal R_{\mathrm{exc}}$, is small and varies weakly for $\bar R\approx0.5a$. $^{\ast}$For $\bar R\approx2a$ no backward contribution was found, as in Extended Data Table~\ref{tab:models}. With the optical excitation density smoothed, this slack vanishes to within numerical accuracy at every gap in both sets.}
\label{tab:R}
\end{table}

\end{document}


\begin{center}
{\large\bfseries Supplementary Information for\\[0.3em] ``Optimal-transport bounds on the quantum geometric response''}\\[0.8em]
Daemo Kang and Naoto Nagaosa
\end{center}

\noindent Equations of the main text are cited as ``Eq.~(1)''; those of this document carry the prefix S.

\setcounter{tocdepth}{1}
\tableofcontents

\section{Wannier density, cumulants and sum rules}
\label{sec:cumulants}

\textbf{Setting.} For concreteness we use a one-dimensional tight-binding representation with lattice constant 1. Orbital $\alpha$ of unit cell $R\in\mathbb Z$ sits at $R+\tau_\alpha$, and the position operator $X$ multiplies the component $\psi(R,\alpha)$ by $R+\tau_\alpha$. Hoppings have finite range, and the bands considered are nondegenerate at every $k$. Bloch functions are written $\psi_{nk}(R,\alpha)=e^{ik(R+\tau_\alpha)}u_{n,\alpha}(k)$, so that $u_n(k+2\pi)=e^{-2\pi i\tau}u_n(k)$ with $\tau=\mathrm{diag}(\tau_\alpha)$ and all inner products of the $u_n$ are $2\pi$-periodic. We write $\partial=\partial_k$ and $\avg{\cdot}=\int_0^{2\pi}\frac{dk}{2\pi}(\cdot)$. Electrons are independent and the temperature is zero. The transport inequalities use only the Wannier density and require its third absolute moment to be finite, which holds for an isolated band with exponentially localized Wannier functions; the form and range of the hopping enter only the bond currents and the speed limit of Section~\ref{sec:first} and the numerical examples.

\textbf{Cumulants.} For an isolated band with a smooth gauge, the Wannier function and its density are
\begin{equation}
w(R,\alpha)=\int_0^{2\pi}\!\frac{dk}{2\pi}\,e^{ik(R+\tau_\alpha)}u_\alpha(k),\qquad p(x)=|w(R,\alpha)|^2\quad\text{at}\quad x=R+\tau_\alpha .
\end{equation}
By Parseval's identity the characteristic function of $p(x)$ is
\begin{equation}
\E\big[e^{-i\beta X}\big]=\avg{\langle u_k|u_{k+\beta}\rangle}.
\label{eq:charfun}
\end{equation}
Expanding in $\beta$ gives the moments $\mu_n=i^n\avg{\langle u|\partial^nu\rangle}$. With $A=i\langle u|\partial u\rangle$, $Q=1-|u\rangle\langle u|$, $|\eta\rangle=Q|\partial u\rangle$ and $g=\langle\eta|\eta\rangle$, one has $|\partial u\rangle=-iA|u\rangle+|\eta\rangle$ and
\begin{equation}
\mu_1=\avg{A},\qquad\mu_2-\mu_1^2=\avg{g}+\big(\avg{A^2}-\avg{A}^2\big).
\end{equation}
The spread is minimal in the gauge $A(k)=\bar x=\gamma_{\mathrm{Zak}}/2\pi$, which defines the MLWF; then $\kappa_2=\avg g$. In this gauge $|\partial^2u\rangle=-\bar x^2|u\rangle-i\bar x|\eta\rangle+|\partial\eta\rangle$ and $\langle u|\partial\eta\rangle=-g$, so that $\mu_3=i\avg{\langle\partial u|\partial^2u\rangle}=\bar x^3+2\bar x\avg g-\avg{\Imm\langle\eta|\partial\eta\rangle}$ and
\begin{equation}
\kappa_3=\mu_3-3\mu_2\mu_1+2\mu_1^3=-\avg{\Imm\langle\eta|\partial\eta\rangle+A\,g}=-\avg{\Imm\Tr\big[P\,\partial P\,\partial^2P\big]},\qquad P=|u\rangle\langle u| .
\label{eq:k3}
\end{equation}
The last two expressions are equal at every $k$ and are gauge invariant. For $H=\bm d\cdot\bm\sigma$ one has $P=\tfrac12(1-\hat{\bm d}\cdot\bm\sigma)$ and
\begin{equation}
g=\tfrac14|\partial\hat{\bm d}|^2,\qquad
\kappa_3=\tfrac14\avg{\hat{\bm d}\cdot(\partial\hat{\bm d}\times\partial^2\hat{\bm d})}=\frac14\,\Big\langle\frac{\bm d\cdot(\bm d'\times\bm d'')}{|\bm d|^3}\Big\rangle_k .
\label{eq:twoband}
\end{equation}

\textbf{General Wannier gauge.} Let $p_u$ be the Wannier density in a smooth gauge $u$. Set $L=i\partial-\bar x_u$ and $b=A-\bar x_u$, where $\bar x_u=\avg A$. The Bloch boundary condition permits integration by parts and $Lu=b\,u+i\eta$. Its squared norm averaged over $k$ gives $\kappa_2[p_u]=\avg{b^2+g}$. For the third central moment, the same integration by parts and $\langle u|\partial\eta\rangle=-g$ give
\[
\begin{aligned}
\kappa_3[p_u]
 &=\Ree\avg{\langle Lu|L(Lu)\rangle}\\
 &=\avg{b^3+(2b-\bar x_u)g-\Imm\langle\eta|\partial\eta\rangle}\\
 &=\kappa_3+\avg{b^3+3b\,g},
\end{aligned}
\]
where the last step uses the gauge-invariant integrand of Eq.~\eqref{eq:k3} and $A=\bar x_u+b$. A change $u\mapsto e^{i\chi}u$ sends $A$ to $A-\partial\chi$. Winding of the phase can therefore translate the centre by an integer number of cells. Starting in the MLWF gauge, opposite periodic phases produce opposite $b$ and hence opposite third-cumulant corrections.

\textbf{Sum rules.} Let $r_{cv}=i\langle u_c|\partial u_v\rangle$ be the interband Berry connection, $r_{cv;k}=\partial r_{cv}-i(A_c-A_v)r_{cv}$ its covariant derivative, and define the shift vector by $|r_{cv}|^2R_{cv}=-\Imm[r_{vc}\,r_{cv;k}]$; where $r_{cv}=|r_{cv}|e^{-i\phi_{cv}}$ this is $R_{cv}=\partial\phi_{cv}+A_c-A_v$. For linearly polarized light \cite{sipe_second-order_2000},
\begin{equation}
\frac{\sigma_1(\omega)}{\omega}=\frac{\pi e^2}{\hbar}\sum_c\int\!\frac{dk}{2\pi}\,|r_{cv}|^2\,\delta(\omega_{cv}-\omega),\qquad
\sshift(\omega)=-\frac{\pi e^3}{\hbar^2}\sum_c\int\!\frac{dk}{2\pi}\,|r_{cv}|^2R_{cv}\,\delta(\omega_{cv}-\omega).
\label{eq:spectra}
\end{equation}
Integration over $\omega$ gives $\int\sigma_1/\omega\,d\omega=(\pi e^2/\hbar)\avg g$ for any number of empty bands, because $\sum_c|r_{cv}|^2=g$, and $\int\sshift\,d\omega=-(\pi e^3/\hbar^2)\,S$ with $S=\sum_c\avg{|r_{cv}|^2R_{cv}}$. For two bands $|\eta\rangle=-ir_{cv}|u_c\rangle$, hence $\langle\eta|\partial\eta\rangle=r_{vc}\partial r_{cv}-iA_c|r_{cv}|^2$ and, at every $k$,
\begin{equation}
|r_{cv}|^2R_{cv}=-\big(\Imm\langle\eta|\partial\eta\rangle+A_v\,g\big).
\label{eq:pointwise}
\end{equation}
Averaging and comparing with Eq.~\eqref{eq:k3} gives $S=\kappa_3$, the second sum rule of Eq.~(3) \cite{patankar_resonance-enhanced_2018,avdoshkin_multistate_2025}.

For the set with $\bar R\approx2a$ of Methods at $m=0.01$, replacing the Bloch function $u_{\mathrm{ML}}(k)$ of the MLWF gauge by $e^{-0.1i\sin k}u_{\mathrm{ML}}(k)$ gives $\kappa_3[p_u]=4.66$ and $\Tc_3[p_u]=4.69$ for the lattice density, whereas $|S|=5.39$. The cubic cost thus exceeds $|\kappa_3[p_u]|$ and falls below the gauge-invariant $|S|$.

\section{First order: transport length}
\label{sec:first}

\textbf{Sliding densities and Landau levels.} A density that translates rigidly, $p_t(x)=p_0(x-\bar x(t))$, has $j(x,t)=(d\bar x/dt)\,p_0(x-\bar x(t))$, which has one sign, so $L_1=\TV$. For a periodic potential that slides at constant speed $v$, $H(t)=U_{vt}H(0)U_{vt}^{-1}$ with $U_s$ the translation by $s$, so each MLWF of an isolated band moves with the potential, $w_t(x)=w_0(x-vt)$, and $L_1=\TV=|C|=1$ over the time $a/v$ in which the potential advances by one period $a$. A Landau level is the same case with $t=k_y$. In the Landau gauge with period $a_y$ in $y$, the states of the $n$th Landau level with the same reduced $k_y$ are $e^{i(k_y+2\pi r/a_y)y}\phi_n(x-k_y\ell^2-ra_x)$ with integer $r$, where $\phi_n$ is the $n$th harmonic-oscillator eigenfunction, $\ell$ the magnetic length and $a_x=2\pi\ell^2/a_y$ the length of the magnetic unit cell. They are orthogonal, and $x$ has no matrix elements between them, so they are the hybrid Wannier functions of that level. Their density $|\phi_n|^2$ is a Gaussian only for $n=0$, but for every $n$ it keeps its shape and translates rigidly by $a_x$ as $k_y$ runs over one period. Hence $L_1=\TV=|C|=1$ in units of $a_x$ for any Landau level.

\textbf{Filled band in the adiabatic limit.} Consider a chain with fixed site positions, one occupied band and a gap that stays open, and let $J^{\mathrm{ad}}(x,t)$ be the net current of the filled band through a cut at $x$ at leading order of the adiabatic response. The occupied-band projector is the sum of the projectors onto the translated MLWFs, so the flows $j$ of the translated copies add up to a periodic flow that reproduces the change of the instantaneous density. It obeys the same continuity equation as $J^{\mathrm{ad}}$ and so differs from it by a function of time only, which vanishes because both give the polarization current, $\int_{\mathrm{cell}}J^{\mathrm{ad}}(x,t)\,dx=d\bar x/dt$ \cite{thouless_quantization_1983,king-smith_theory_1993}. The triangle inequality for the sum over translations gives, per unit cell,
\begin{equation}
L_1\;\ge\;\Gcut^{\mathrm{ad}}:=\int_0^T\!dt\int_{\mathrm{cell}}\!dx\,|J^{\mathrm{ad}}(x,t)|\;\ge\;\TV\;\ge\;|C| .
\end{equation}
With nearest-neighbour hopping one bond crosses each cut, and $J^{\mathrm{ad}}(x,t)$ is the current on that bond. For a Rice--Mele pump with equally spaced orbitals, hoppings $1\pm\delta_0\cos\vartheta$ and staggered potential $\Delta_0\sin\vartheta+\Delta_1\sin3\vartheta$, where the phase $\vartheta$ advances by $2\pi$ over the cycle and $(\delta_0,\Delta_0,\Delta_1)=(0.5,0.8,1.2)$, the instantaneous MLWFs give $L_1=2.99$, $\Gcut^{\mathrm{ad}}=2.72$ and $\TV=2.60$, with $|C|=1$. Time evolution over a period $T=6400$ with a smooth start and stop reproduces these values of $\Gcut^{\mathrm{ad}}$ and $\TV$.

\textbf{Speed limit.} The limit concerns the actual state, not the instantaneous MLWF. For nearest-neighbour hoppings $t_n(t)$, the particle current through bond $n$ is $J_n=(2/\hbar)\,\Imm[t_n\langle c^\dagger_{n+1}c_n\rangle]$. The one-body density matrix is positive, so $|\langle c^\dagger_{n+1}c_n\rangle|\le\sqrt{n_nn_{n+1}}$ with $n_n$ the site occupations, and for a lattice-periodic state with $\nu$ particles per unit cell $\sum_{b\in\mathrm{cell}}\sqrt{n_bn_{b+1}}\le\nu$. With $v^*(t)=\max_b2|t_b|\Delta x_b/\hbar$ and $Q_T=\int_0^Tdt\sum_{b\in\mathrm{cell}}\Delta x_bJ_b$ the number of particles pumped through a unit cell,
\begin{equation}
|Q_T|\;\le\;\Gcut^{\mathrm{dyn}}:=\int_0^T\!dt\sum_{b\in\mathrm{cell}}\Delta x_b\,|J_b|\;\le\;\nu\int_0^T\!v^*\,dt .
\label{eq:speed}
\end{equation}
Equation~\eqref{eq:speed} holds for any time evolution, also with density--density interactions, which leave the bond-current operators unchanged. For one filled band $\nu=1$, and $Q_T\to C$ in the adiabatic and thermodynamic limits \cite{niu_quantised_1984}. If $|Q_T-C|\le\varepsilon$ and $v^*\le v_{\max}$, then $T\ge\max(|C|-\varepsilon,0)/(\nu v_{\max})$, as stated in Methods for $\nu=1$.

\section{Gap closings}
\label{sec:gap}

\subsection{Leading divergence}

Consider a smooth two-band Hamiltonian $H(k;m)=\bm d(k;m)\cdot\bm\sigma$ with a single gap closing as $m\to0$, while the spectrum remains gapped away from the closing momentum. At the gap minimum $k_0$, define
\[
\bm e_2=\frac{\bm d(k_0)}{m},\qquad
\bm e_1=\frac{\bm d'(k_0)}{v},\qquad
\bm e_3=\bm e_1\times\bm e_2,\qquad
\beta_\perp=\tfrac12\,\bm e_3\cdot\bm d''(k_0),
\]
where $m=E_g/2$ and $v=|\bm d'(k_0)|$. We call the closing generic when $v\to v_0>0$ and $\beta_\perp\to\beta_0\neq0$.

At a generic closing the second and third cumulants diverge as
\begin{equation}
\kappa_2\sim\frac{v}{16m},\qquad\kappa_3\sim-\frac{\beta_\perp}{2\pi m},
\label{eq:sm_gap_leading}
\end{equation}
as derived in Methods.

\subsection{A sufficient condition for asymptotic tightness}

For a lattice density $p_{\mathrm{lat}}(y)$, let $p_{\mathrm{cg}}(y)$ be its convolution with the uniform distribution on $[-a/2,a/2]$. This symmetric smoothing preserves the centre and the third cumulant, since cumulants of independent random variables add. Consequently, $|\kappa_3|\le\Tc_3[p_{\mathrm{cg}}]$ remains a bound on the same response. In this subsection, $\dF$, $I_-$ and $\mathcal R$ refer to $p_{\mathrm{cg}}$.

Let $s_\kappa=\sgn\kappa_3$ and define
\[
I_-=\int_0^\infty3y^2\max\{-s_\kappa\,\dF(y),0\}\,dy .
\]
Equation~(10) of the main text gives the exact identities
\begin{equation}
\Tc_3=|\kappa_3|+2I_-,\qquad
1-\mathcal R=\frac{2I_-}{|\kappa_3|+2I_-}.
\label{eq:sm_gap_slack}
\end{equation}
Thus, at a generic closing, a bound $I_-\le C$ independent of $m$ is sufficient for $1-\mathcal R=O(m)$. More generally, asymptotic tightness requires only $I_-/|\kappa_3|\to0$. The response can therefore approach the bound even when the absolute difference $\Tc_3-|\kappa_3|$ remains finite. We do not establish bounded $I_-$ for all generic lattice models; below we test this condition numerically.

\subsection{Numerical evidence and limitations}

We use the Rice--Mele model with third-neighbour hopping specified in Methods, with the parameter sets of Extended Data Table~1. For the set with mean shift vector $\bar R\approx0.5a$, Extended Data Table~2 shows that $I_-$ remains between $0.0083$ and $0.0089$ as $m$ decreases from $0.1$ to $10^{-4}$, while $|\kappa_3|$ grows approximately as $m^{-1}$. The relative slack $1-\mathcal R$ decreases approximately linearly with $m$; in the tables it is written $1-\mathcal R_{\mathrm{cg}}$. These results support the sufficient condition above over the sampled range. At every sampled gap, $s_\kappa\dF(y)>0$ for $y>0.8a$ within numerical accuracy: all backward transport lies within $0.8a$ of the centre, while the tail extends over $\xi=v/m$, from $7a$ to $7\times10^3a$. At $m=0.001$, the four parameter sets of Extended Data Table~1 have $\mathcal R[p_{\mathrm{cg}}]>0.999$, and in the parameter scan of Methods $\mathcal R[p_{\mathrm{cg}}]\ge0.99$ for the 69 sets with $|\beta_\perp|>0.02$.

Smoothing matters. For the lattice density of the set with $\bar R\approx0.5a$, $1-\mathcal R[p_{\mathrm{lat}}]$ instead approaches about $0.1$ over the sampled range. Lattice-scale sign changes of $\dF$ can contribute to the gross transport even when they cancel in the signed integral for $\kappa_3$. Thus, a diverging response alone does not imply saturation of the lattice-density bound.

The excitation-density bound of Eq.~(12) depends on lattice-scale structure in the same way, although less strongly. Evaluated from the lattice density, $\mathcal R_{\mathrm{exc}}=|\kappa_3|/\Bexc$ exceeds $0.9999$ for the four parameter sets of Extended Data Table~1, including the set with $\bar R=-0.26a$, for which $\mathcal R_{\mathrm{lat}}=|\kappa_3|/\Tc_3[p_{\mathrm{lat}}]$ is only $0.56$. For the set with $\bar R\approx0.5a$ the slack $1-\mathcal R_{\mathrm{exc}}$ varies weakly with the gap, from $6\times10^{-5}$ to $2\times10^{-5}$ over the sampled range (Extended Data Table~2). These four sets have mean shift vectors $|\bar R|\ge0.26a$. In the parameter scan, $\mathcal R_{\mathrm{exc}}\ge0.999$ for all 35 sets with $|\bar R|\ge a/2$, but it falls as low as $0.06$ when $|\bar R|$ is much smaller than the lattice constant (Extended Data Fig.~1).

Smoothing the optical excitation density over one lattice constant removes this dependence. Let $q_{\mathrm{cg}}(y)$ be the convolution of $q(y)$ with the uniform distribution on $[-a/2,a/2]$. The convolution preserves the mean of $q(y)$, so that the mean-displacement inequality gives $|\kappa_3|\le(\kappa_2/2)\,W_1(q_{\mathrm{cg}},\tilde q_{\mathrm{cg}})$. This cost is never larger than $\Bexc$. If the same independent variable is added to both ends of an optimal plan between $q(y)$ and $\tilde q(y)$, the result is a plan between $q_{\mathrm{cg}}(y)$ and $\tilde q_{\mathrm{cg}}(y)$ with the same displacements, so that $W_1(q_{\mathrm{cg}},\tilde q_{\mathrm{cg}})\le W_1(q,\tilde q)$. For the two sets of Extended Data Table~2 at every sampled gap, and for 69 of the 72 sets of the scan, the smoothed cost equals $|\kappa_3|$ to within numerical accuracy. In these cases all of the smoothed optical excitation density moves in one direction. This is a numerical observation and not a proof of equality. The remaining three sets have $|\beta_\perp|<0.01$ and are close to the non-generic case discussed next.

The genericity condition also matters. In the Rice--Mele model without third-neighbour hopping and with equally spaced orbitals, $\tau_B=1/2$,
\[
\bm d(k)=\big(2\cos(k/2),\,-2\delta\sin(k/2),\,\Delta\big),\qquad
2\delta=m\sin\theta,\quad\Delta=m\cos\theta,
\]
one has $\beta_\perp=m\sin(2\theta)/16$ and $\kappa_3\to-\sin(2\theta)/(32\pi)$. The response remains finite, so the divergent-response argument does not apply. For $\theta=\pi/4$, the smoothed ratio is $0.26$, $0.17$ and $0.12$ at $m=10^{-1}$, $10^{-2}$ and $10^{-3}$, respectively.

\FloatBarrier
\section{More bands and higher dimensions}
\label{sec:bands}

The optical excitation density for several bands and the identity $\langle\chi_{cv}|X-\bar x_v|\chi_{cv}\rangle=\avg{|r_{cv}|^2R_{cv}}$ are derived in Methods. This section collects the remaining steps.

\subsection{Sum rules and the bound}

For nondegenerate occupied bands $v$ and empty bands $c$, the density $\rho(y)$ of Methods has total weight $M=\sum_{v,c}\avg{|r_{cv}|^2}=\avg g$, with $g$ the quantum metric of the occupied subspace, and first moment $S=\sum_{v,c}\avg{|r_{cv}|^2R_{cv}}$. For $M>0$ the optical excitation density is $q_{\mathrm{opt}}(y)=\rho(y)/M$, with mirror image $\tilde q_{\mathrm{opt}}(y)=q_{\mathrm{opt}}(-y)$, and the mean-displacement inequality of Methods gives
\begin{equation}
S=M\int y\,q_{\mathrm{opt}}(y)\,dy,\qquad
|S|\le\frac M2\,W_1(q_{\mathrm{opt}},\tilde q_{\mathrm{opt}}).
\label{eq:sm_multiband_bound}
\end{equation}
The factor $1/2$ appears because reflection reverses the first moment. If $M=0$, the optical transitions and $S$ vanish. The optical sum rules for several bands \cite{sipe_second-order_2000} are
\[
\int_0^\infty\frac{\sigma_1(\omega)}{\omega}\,d\omega=\frac{\pi e^2}{\hbar}\,M,\qquad
\int_0^\infty\sshift(\omega)\,d\omega=-\frac{\pi e^3}{\hbar^2}\,S,
\]
so that Eq.~\eqref{eq:sm_multiband_bound} gives Eq.~(13) of the main text with $q(y)$ replaced by $q_{\mathrm{opt}}(y)$.

\subsection{Higher dimensions}

Consider orthogonal primitive directions and, for simplicity, one occupied band. Let $x$ be the current direction, $b$ the light-polarization direction and $\bm k=(k_x,\kperp)$. At fixed $\kperp$, choose $A_v^x=\bar x(\kperp)$ and repeat the construction of Methods, Fourier transforming along $k_x$ and replacing $r_{cv}$ by $r_{cv}^b=i\langle u_c|\partial_{k_b}u_v\rangle$. Denote the resulting normalized distribution by $q_{\kperp}^{\,b}(y)$ and its optical weight by $M^b(\kperp)=\sum_c\langle|r_{cv}^b|^2\rangle_{k_x}$.

The position identity now contains $\partial_{k_x}-i(A_c^x-A_v^x)$ and therefore gives the shift response along $x$. Applying the one-dimensional bound on each slice and integrating over transverse momentum yields
\begin{equation}
|S^{xbb}|\le\frac12\intperp M^b(\kperp)\,W_1\big(q_{\kperp}^{\,b},\tilde q_{\kperp}^{\,b}\big),
\label{eq:sm_higher_dim_bound}
\end{equation}
where $[d\kperp]$ is the normalized transverse Brillouin-zone measure and $S^{xbb}$ gives the integrated shift conductivity, $\int_0^\infty\sigma^{x;bb}(\omega)\,d\omega=-(\pi e^3/\hbar^2)\,S^{xbb}$. Slices with zero optical weight contribute zero.

For $b=x$ and one empty band, the unnormalized optical excitation density is $y^2p_{\kperp}(y)$, where $p_{\kperp}(y)$ is the hybrid Wannier density centred at $y=0$. Hence
\begin{equation}
S^{xxx}=\intperp\kappa_3[p_{\kperp}],\qquad
|S^{xxx}|\le\intperp\Bexc[p_{\kperp}]\le\intperp\Tc_3[p_{\kperp}].
\label{eq:sm_hybrid_bound}
\end{equation}
For other polarizations or additional empty bands, the component densities enter explicitly through Eq.~\eqref{eq:sm_higher_dim_bound}.

\begingroup
\small
\def\urlprefix\url#1.{}
\bibliographystyle{naturemag}
\bibliography{OT_bound}
\endgroup